\documentclass[letterpaper,11pt]{article}
\pdfoutput=1 
\usepackage[utf8]{inputenc}

\usepackage[margin=1in]{geometry}
\usepackage{amsfonts}
\usepackage{amsmath}
\usepackage{amssymb}
\usepackage{amsthm}
\usepackage{graphicx}
\usepackage{float}
\usepackage{bbm}
\usepackage[font=small,labelfont=bf]{caption} 
\allowdisplaybreaks

\usepackage{bold-extra} 

\usepackage{hyperref}
\usepackage[svgnames]{xcolor}
\hypersetup{colorlinks={true},urlcolor={blue},linkcolor={DarkBlue},citecolor=[named]{DarkGreen}}

\usepackage{microtype}
\usepackage[capitalise,nameinlink,noabbrev]{cleveref}

\usepackage{xspace}

\usepackage{tikz}
\usepackage{pgfplots}
\pgfplotsset{compat=newest}
\usetikzlibrary{arrows.meta}
\usetikzlibrary{matrix,arrows,shapes,positioning,calc,snakes,decorations.markings,math}
\usetikzlibrary{arrows.meta}
\tikzset{>={Latex[width=5mm,length=5mm]}}

\pgfdeclarelayer{background}
\pgfsetlayers{background,main}

\usetikzlibrary{intersections,decorations.pathreplacing}

\usepackage{doi}

\theoremstyle{definition}

\theoremstyle{plain}
\newtheorem{theorem}{Theorem}[section]
\newtheorem{lemma}[theorem]{Lemma}

\newtheorem*{lemma*}{Lemma}
\newtheorem*{theorem*}{Theorem}
\newtheorem*{desiredlemma*}{Desired Lemma}

\theoremstyle{remark}

\Crefname{claim}{Claim}{Claims}

\def\fp/{\textup{\textsf{FP}}}
\def\p/{\textup{\textsf{P}}}
\def\np/{\textup{\textsf{NP}}}
\def\conp/{\textup{\textsf{co-NP}}}
\def\fnp/{\textup{\textsf{FNP}}}
\def\tfnp/{\textup{\textsf{TFNP}}}
\def\ptfnp/{\textup{\textsf{PTFNP}}}
\def\ppa/{\textup{\textsf{PPA}}}
\def\ppad/{\textup{\textsf{PPAD}}}
\def\ppads/{\textup{\textsf{PPADS}}}
\def\ppp/{\textup{\textsf{PPP}}}
\def\pwpp/{\textup{\textsf{PWPP}}}
\def\pls/{\textup{\textsf{PLS}}}
\def\cls/{\textup{\textsf{CLS}}}
\def\ppadpls/{\textup{$\textsf{PPAD} \cap \textsf{PLS}$}}
\def\ppapls/{\textup{$\textsf{PPA} \cap \textsf{PLS}$}}
\def\eopl/{\textup{\textsf{EOPL}}}
\def\sopl/{\textup{\textsf{SOPL}}}
\def\ueopl/{\textup{\textsf{UEOPL}}}
\def\fixp/{\textup{\textsf{FIXP}}}
\def\bu/{\textup{\textsf{BU}}}
\def\linearfixp/{\textup{\textsf{Linear-FIXP}}}
\def\pspace/{\textup{\textsf{PSPACE}}}

\def\UEOPL{\ensuremath{\mathsf{UEOPL}}\xspace}

\usepackage[inline]{enumitem}

\newcommand{\eps}{\varepsilon}

\newcommand{\blank}{\ensuremath{\mathtt{*}}}

\title{Finding the Sink Takes More Time: An Almost Cubic Lower Bound for Finding the Sink of a USO}

\author{
\begin{tabular}{cc}
& \\
\textbf{Eleni Batziou} & \textbf{John Fearnley}\\
\small{Archimedes/Athena RC, Greece } & \small{University of Liverpool, UK}\\
\href{mailto:e.batziou@athenarc.gr}{\small{\texttt{e.batziou@athenarc.gr}}} & \href{mailto:john.fearnley@liverpool.ac.uk}{\small{\texttt{john.fearnley@liverpool.ac.uk}}}\\
& \\
\textbf{Alexandros Hollender} & \textbf{Rahul Savani}\\
\small{Technical University of Munich, Germany} & \small{University of Liverpool, UK}\\
\href{mailto:alexandros.hollender@tum.de}{\small{\texttt{alexandros.hollender@tum.de}}} & \href{mailto:rahul.savani@liverpool.ac.uk}{\small{\texttt{rahul.savani@liverpool.ac.uk}}}\\
& \\
\end{tabular}
}

\date{}
 
\begin{document}

\maketitle

\begin{abstract}
We provide new query lower bounds for the Unique Sink Orientation (USO) problem.
Prior work has shown that deterministic algorithms for the problem require
$\Omega(d^2/\log d)$ queries in the worst case, while randomized algorithms
require $\Omega(d)$ queries. We improve both bounds: we show that deterministic
algorithms require 
$\Omega(d^3/\log d)$ queries and randomized algorithms require $\Omega(d^2/\log d)$ queries.
\end{abstract}

\vfill

{\small
\paragraph{\bf AI usage disclosure.}  
ChatGPT \{6, 6.2, 6.3\}-Astra were the primary AI tools
used during the development of this paper. The results were discovered 
by ChatGPT 6-Astra during extensive discussions about the problem with the authors.
All text in the main body of the paper was written by the authors, with the models being used to help with the planning of the structure of the write-up and for copy editing purposes. 
The proofs in the appendix were generated by the models from the statements in the main body.
The authors accept all responsibility for the correctness of the results. 
}

\newpage

\section{Introduction}

A \textit{unique sink orientation} (USO) of the $d$-dimensional hypercube $\{0,1\}^d$ is an orientation of its edges in which every face has exactly one sink. A \textit{face} is a subcube obtained by fixing some of the dimensions to either zero or one, and a \textit{sink} of that face is a vertex at which all incident edges that lie within the face are directed towards it. Since the entire cube is a face, a USO has a unique global sink. An orientation is an Acyclic USO (AUSO) if it contains no directed cycles. In this paper, we study the query complexity of finding the global sink.

Szab\'o and Welzl \cite{SW01} were the first to introduce USOs, building on an observation of Stickney and Watson \cite{StickneyWatson78}. They showed that the candidate solutions of a non-degenerate P-matrix linear complementarity problem (P-LCP) can be arranged as vertices of a cube whose edges are oriented according to the corresponding pivot steps. The resulting orientation is a USO and its global sink corresponds to the unique solution of the P-LCP. G\"artner and Schurr \cite{GartnerSchurr06} later showed that arbitrary linear programs can be reduced to the problem of finding the sink of a USO.

As USOs have size exponential in $d$, we assume that the orientation is given as a black box and that it is promised to be a USO. A query at a vertex reveals the orientation of its $d$ incident edges. The algorithm can choose each query based on the previous ones and computation between queries is free. The algorithm must output the unique sink of the cube and a query at the output vertex suffices to verify it is indeed the sink.

Schurr and Szab\'o \cite{SS04} proved that any deterministic algorithm requires $\Omega(d^2 / \log d)$ queries in the worst case, even if the orientation is promised to be acyclic. In their proof, the adversary constructs the orientation step by step as it answers the queries asked by the algorithm. If the algorithm is allowed to use randomness, different sequences of queries can lead the adversary to construct different orientations, so the lower bound does not apply to randomized algorithms.

For randomized algorithms, the only previously known lower bound was a linear lower bound of $d/2$ queries, also by Schurr and Szab\'o~\cite{SS04}. They raised the question of whether any nonlinear lower bound could be obtained, possibly by extending their deterministic construction. More recently, Hansen and Zwick \cite{HZ26} reiterated the same question.

\paragraph{\bf Our contribution.} 

We give the first superlinear randomized query lower bound for finding the sink of a USO, improving on the linear bound of $d/2$ queries of Schurr and Szab\'o \cite{SS04}. We show that every randomized algorithm that finds the sink of a $d$-dimensional AUSO with constant probability requires $\Omega (d^2 / \log d)$ queries in expectation. This extends the deterministic lower bound of Schurr and Szab\'o \cite{SS04} to randomized algorithms. 

For general USOs, we improve the deterministic lower bound by a factor of $d$. We show that every deterministic algorithm that finds the sink of a $d$-dimensional USO must make $\Omega(d^3 / \log d)$ queries in the worst case.

Both proofs build on an idea of Schurr and Szab\'o \cite{SS04}. In their approach, after answering $\Theta(d)$ queries, the adversary can fix $O(\log d)$ coordinates and force the algorithm to solve the same problem again on the resulting face. For the randomized lower bound, we show how to choose this face before the algorithm makes the first query. We can then construct a distribution over AUSOs that is hard for every deterministic algorithm and apply Yao's principle. 

For the deterministic lower bound, we maintain a tree of adversaries whose leaves correspond to disjoint faces of the cube. After answering $\Theta(d^2)$ queries, we can fix $O(\log d)$ coordinates to obtain a hidden face that contains no queried vertex. We show how to modify the orientations maintained by the adversaries at the leaves of the tree so that the global sink must lie in the hidden face, while preserving all previous answers. We can then repeat the same construction recursively inside the hidden face.

\subsection{Related Work}

\paragraph{\bf Lower bounds.}
Schurr and Szab\'o \cite{SS04} proved the first almost quadratic lower bound on the number of vertex queries required to find the sink of a USO, which holds even on AUSOs. They also stated a randomized lower bound of $d/2$ queries, which holds even for the class of decomposable USOs, which we call recursively combed orientations. Aldous \cite{Aldous83} proved a randomized lower bound of $2^{d/2 - o(d)}$ function evaluations for finding the unique local minimum of a function on a $d$-dimensional hypercube. As noted by Schurr and Szab\'o \cite{SS04}, this bound does not immediately transfer to USOs, since the uniqueness of the local minimum is only guaranteed for the entire cube and does not need to hold for every face.

Stronger lower bounds are known for specific randomized pivot rules, namely algorithms that move along directed edges of the cube by making randomized choices. Random-Facet recursively finds the sink of a uniformly chosen facet containing the current vertex and crosses to the opposite facet if necessary, a procedure that can take $2^{\Omega(\sqrt{d})}$ steps in expectation on AUSOs \cite{Matousek94}. Hansen and Zwick \cite{HZ16} showed that Random-Edge, which moves along a uniformly chosen outgoing edge at each step, is slower than Random-Facet on AUSOs and requires $2^{\Omega(\sqrt{d \log d})}$ steps in expectation, thus improving the earlier lower bound of $2^{\Omega(\sqrt[3]{d})}$ due to Matou\v{s}ek and Szab\'o \cite{MatousekSzabo06}.

A USO is called \textit{realizable} if it arises from a non-degenerate P-LCP via the construction of Stickney and Watson \cite{StickneyWatson78}. Weber and Widmer \cite{WeberWidmer22} showed that the promise of realizability can reduce the query complexity of finding the sink of \textit{Matou\v{s}ek  USOs}. For this class, they proved a deterministic lower bound of $d$ queries, while $O(\log^2 d)$ queries suffice for the realizable subclass.

\paragraph{\bf Upper bounds.}
Szab\'o and Welzl \cite{SW01} obtained a deterministic algorithm that finds the sink of a $d$-dimensional USO using $O(1.61^d)$ queries and a randomized algorithm that uses $O(1.47^d)$ queries in expectation. An improvement of the randomized bound to $O(1.438^d)$ by using an optimal strategy for the three-dimensional cube is attributed to Rote \cite{Tessaro04}. For AUSOs, G\"artner \cite{Gartner02} showed that the Random-Facet algorithm uses at most $e^{2 \sqrt{d}}$ queries in expectation, building on the algorithms of Kalai \cite{Kalai92} and Matou\v{s}ek et al. \cite{MSW96} for linear programming. Hansen and Zwick \cite{HZ26} recently gave a randomized algorithm that improves this bound to $e^{\sqrt{(2+o(1))d}}$.

\paragraph{\bf Complexity.}
Fearnley et al. \cite{FGMS20} introduced the complexity class \UEOPL, a restricted subclass of \cls/, intended to capture problems with unique solutions. They showed that the total versions of the USO problem and P-LCP lie in \UEOPL. In the total version of the USO problem, the orientation is not promised to be a USO, and the algorithm must either find a sink or return a violation of the USO property. Marques \cite{Marques24} studied the total version of the USO problem and adapted several known algorithms to this setting. Note that any query lower bound for the promise version of the problem immediately transfers to the total version.

\subsection{Technical Overview}

In this section, we present an overview of the approach we use to obtain our lower bounds. In order to obtain these new lower bounds, we introduce the \emph{face surgery} framework. This is a generalization of the approach used by Schurr and Szab\'o \cite{SS04} for their lower bound, and it is crucially used in both of our lower bounds. We begin with a reformulation of the Schurr-Szab\'o lower bound using this new face surgery technique.

\paragraph{\bf The Schurr-Szab\'o lower bound using face surgery.}

Their lower bound proof proceeds by providing an adversary that is able to fool any deterministic algorithm that performs at most $C d^2 / \log d$ queries, for some sufficiently small constant $C>0$. In other words, any such algorithm is unable to locate the solution of the USO constructed by the adversary.

The goal of the adversary is to maintain a USO that is consistent with all the queries so far without revealing a solution for as long as possible. It is not too hard to obtain an $\Omega(d)$ query lower bound for the problem (see, e.g., \cite[Proposition~7]{SS04}). However, in order to go beyond that, a recursive approach is used. For the first $d - \log d$ queries, the adversary proceeds in a manner similar to the linear lower bound. Once this number of queries is reached, instead of continuing with this strategy, which would only yield an $\Omega(d)$ lower bound, the adversary finds a face of dimension $d - \log d$ that has not been queried at all so far. Then, the same adversary strategy that was applied to the original $d$-dimensional cube is applied to this lower dimensional cube. Since the dimension decreases only by at most $\log d$ in each recursive call, the first $(d/2) / \log d$ calls will each consume at least $d/2$ queries of the algorithm. As a result, this yields a $\Omega(d^2 / \log d)$ query lower bound.

In order to make this recursive approach work, it is crucial for the adversary to be able to arbitrarily design the USO inside the recursively chosen face, without being constrained by previous queries. Schurr and Szab\'o show that this is the case, as long as the adversary ensures that the face on which we recurse is \emph{absorbing}: all edges with exactly one endpoint in the face must point towards the face. As long as the face on which the adversary recurses is absorbing, the adversary will be able to substitute an arbitrary lower dimensional USO in that face, without breaking the USO condition. Thus, the adversary approach can be applied inside the recursion independently from all previous queries.

Schurr and Szab\'o use a somewhat ad-hoc construction to show that there exists a face that has not been queried and that can be made absorbing in a USO that agrees with all queries so far. We observe that the USO maintained by their adversary during the first $d - \log d$ queries is \emph{recursively combed} and that all queries made so far are \emph{safe} for the chosen face.

\begin{description}
    \item[Recursively combed.] A USO is recursively combed if there exists a dimension $i$ such that all edges along that dimension are oriented in the same direction, and if each of the two faces $v_i = 0$ and $v_i = 1$ are also recursively combed. We note that Schurr and Szab\'o~\cite{SS04} use the term \emph{decomposable} instead. Furthermore, it is easy to see that every recursively combed USO is in fact an AUSO.
    \item[Safe queries.] A query is safe with respect to a face, if the query point does not lie on the face and if the query answer has an edge pointing towards the face in at least some dimension.
\end{description}

Given that the USO maintained by the adversary is recursively combed and that all queries are safe for the chosen face, we can immediately finalize the argument by applying the following new lemma.

\begin{description}
    \item[Face surgery lemma.] Given a recursively combed USO and a face $f$, it is possible to modify the USO so that $f$ becomes absorbing without changing the orientation of any safe vertex. Furthermore, the resulting USO is acyclic.
\end{description}

Once we have this absorbing face $f$, we can then use the same adversary strategy from scratch inside $f$. As explained above, this yields the $\Omega(d^2 / \log(d))$ lower bound for AUSOs.

\paragraph{\bf An almost quadratic randomized lower bound.}

With our face surgery machinery in place, we are now ready to prove the first superlinear lower bound for randomized algorithms. By Yao's lemma, it suffices to provide a distribution over USOs on which any deterministic algorithm requires $\Omega(d^2 / \log d)$ queries in expectation.

We construct such a distribution by drawing inspiration from the aforementioned deterministic adversary. The distribution is defined recursively:
\begin{enumerate}
    \item First, pick a random recursively combed USO on the $d$-dimensional cube using a particular distribution with a fixed coordinate order.
    \item Then, pick a random $(d - O(\log d))$-dimensional face of the cube and call it the \emph{hidden face}.
    \item Modify the original USO by applying the face surgery lemma on the hidden face.
    \item Now that the hidden face is absorbing, independently generate an AUSO on this face by using the same method recursively and then substitute it into the hidden face.
\end{enumerate}

We show that, with high probability, any fixed deterministic algorithm will not have made any query inside the hidden face after $d/64$ queries. This is argued by showing that with high probability the algorithm will only query vertices that are safe for the hidden face. Since the face surgery does not modify the orientation at those vertices, the algorithm has only seen responses to queries that are consistent with the random recursively combed USO from step 1. This USO does not carry any information about where the hidden face is, and thus, with high probability, the algorithm will not be able to query a vertex in the hidden face.

As a result, after $d/64$ queries, the algorithm will still not have any information about the lower-dimensional subproblem. By applying the same argument recursively, it will require another $\Omega(d)$ queries to solve the subproblem, i.e., to find the face hidden inside it. The dimension of the subproblem shrinks by $O(\log d)$ in each recursive step, and so, similarly to above, this yields an $\Omega(d^2 / \log d)$ lower bound on the number of queries.

\paragraph{\bf An almost cubic deterministic lower bound.}

In order to prove the deterministic $\Omega(d^3 / \log d)$ lower bound, we follow the same general recipe as in \cite{SS04}. Namely, we first force the algorithm to make a certain number of queries, then we pick a hidden face and make it absorbing, before recursing into that ``clean'' face. We will still pick a hidden face of dimension $d - O(\log d)$ as before. As a result, in order to obtain an $\Omega(d^3 / \log d)$ lower bound, we need to find a way to force the algorithm to make $\Omega(d^2)$ queries before we commit to a hidden face, instead of only $\Omega(d)$ queries.

In order to achieve this, we use the adversary of Schurr and Szab\'o~\cite{SS04} as the basic building block in a \emph{tree adversary construction}. At the beginning, the tree only consists of the root node, which corresponds to the entire cube $\{0,1\}^d$. For the first $Q := d/8$ queries, we simply use the \cite{SS04} adversary. After the $Q$th query has been answered, we split the cube along some dimension $i$ and create two new child nodes, one for each of the two faces $v_i = 0$ and $v_i = 1$. We also pick a preferred child among the two and we orient the edges along dimension $i$ towards the face of the preferred child. We pick the dimension $i$ and preferred child in a way that ensures the following: at most $2Q/3$ of the existing queries lie in the face of the preferred child. Finally, we endow each of the two child nodes with their own fresh copy of the \cite{SS04} adversary: the adversary is restricted to the face of the child and it is already initialized with all the existing queries that lie in that face. 

We then continue as above. Whenever a query arrives, we locate which leaf in the tree is responsible for it, and we use its adversary to answer the query. As soon as the number of queries in a leaf (including the ones it inherited from its parent) reach $Q$, we stop using that adversary, and create two children using the same mechanism as described above for the root. To make this tree approach work, we actually have to make some minor but subtle modifications to the \cite{SS04} adversary, but we ignore this in this overview.

Since every preferred child starts with at most $2Q/3$ inherited queries, it will ``consume'' at least $Q/3$ queries before splitting into two new children. This means that after the first $Q^2$ queries of the algorithm, every path from the root to a leaf contains at most $Q^2/(Q/3) = 3Q$ preferred nodes. However, this does not suffice to bound the depth of the tree. Indeed, a non-preferred child can inherit all of the $Q$ queries of its parent, and thus split immediately without consuming any additional queries. In order to avoid this, we \emph{seal} any leaf that has been generated by a large number of non-preferred splits. Namely, if the path from a new leaf to the root contains $Q$ non-preferred nodes, then we commit to a fixed recursively combed orientation for its face and do not split it further. This ensures that the depth of the tree is at most $3Q + Q = 4Q$ after $Q^2$ queries. As a result, since $4Q = d/2$, we do not run out of dimensions along which to split when building the tree. As a remark, we note that it is important that we only seal leaves that have many non-preferred ancestors. Sealing a non-preferred leaf with few such ancestors would constrain our freedom significantly and make it impossible to ensure the existence of a good hidden face of dimension $d - O(\log d)$.

During a splitting operation, we mentioned earlier that we orient all edges along dimension $i$ towards the face of the preferred child. Unfortunately, this is actually not always possible. The answers to some previous queries might contradict this choice and so we cannot orient all the edges in the preferred direction. Nevertheless, we show that by adding some additional ``fake'' queries (which constrain the new adversaries) we can still maintain the USO condition despite those incorrectly oriented edges. Although this construction preserves the USO property, it can introduce directed cycles. This is precisely where our proof fails to extend to AUSOs.

The crucial and most technical part of the argument is to show that after answering the first $Q^2$ queries according to the adversary tree, we can then pick a hidden face of dimension $d - O(\log d)$ and make it absorbing without changing the answer to any existing query. The existence of such a face is shown via a probabilistic argument.

Unfortunately, even once we have found a good hidden face, we cannot directly apply the face surgery lemma to make it absorbing. This is because the lemma requires the USO on which it is applied to be recursively combed, but our queries will not be consistent with such an USO in general. Instead, we show that we can apply the face surgery lemma separately on each relevant leaf of the tree and then carefully glue the orientations back together. We thus ensure that the hidden face is absorbing, and we can apply our adversary construction recursively to it.

\section{Preliminaries}

\paragraph{\bf Unique sink orientations.}

Let $C = \{0, 1\}^d$ be the $d$-dimensional hypercube. We interpret each vertex
of $C$ as a bit-string, and we use $\oplus$ to denote the bit-wise XOR
operation on two vertices. The \emph{edges} of the cube consist of pairs of
vertices $(v, u)$ whose bit-strings differ in exactly one bit.

An
\emph{orientation} of $C$ gives a direction to each edge of $C$. 
This is given formally by the \emph{out-map} function $\Psi : C \rightarrow \{0, 1\}^d$, that 
assigns a bit-string to each $v$ vertex of~$C$ giving the orientation of the
edges at $v$: if $(v, u)$ is the edge from $v$ in dimension $i$, then 
\begin{itemize}
\item if $\Psi(v)_i = 0$ then the edge between $v$ and $u$ is oriented towards
$v$, and
\item If $\Psi(v)_i = 1$ then the edge between $v$ and $u$ is oriented towards
$u$.
\end{itemize}
The orientation is required to be consistent in the sense that for each edge
$(v, u)$ in dimension $i$ we have  $\Psi(v)_i \oplus \Psi(u)_i = 1$, meaning
that $v$ and $u$ agree on the orientation of the edge between them.

A \emph{face} of $C$ is a subset of $C$ in which some coordinates have been
fixed. Formally, a face is defined by a sequence $f = (f_1, f_2, \dots, f_d)$,
where each $f_i$ is either $0$, $1$, or $\blank$, and the sub-cube defined by
$f$ is the set of vertices $F(f) = \{v \in C \; : \; \text{$v_i = f_i$ whenever
$f_i \ne \blank$}\}$. We say that a dimension $i$ is \emph{free} in $f$ if $f_i
= \blank$, and we say that it is \emph{fixed} otherwise. A \emph{facet} of a
cube is a face $f$ that has one less dimension, meaning that there is exactly
one $i$ such that $f_i \ne \blank$.

A vertex $v \in C$ is a \emph{sink} if all of the edges of $v$ are directed
towards $v$, meaning that $\Psi(v)_i = 0$ for all $i$. Given a face $f$, a
vertex $v \in F(f)$ is a \emph{sink of $f$} if it is a sink of the sub-cube defined by
$f$, meaning that $\Psi(v)_i = 0$ whenever $f_i = \blank$.

A \emph{unique sink orientation} (USO) is an orientation in which
\emph{every} face has a unique sink. Since $f = (\blank, \blank, \dots, \blank)$
is a face, this also implies that the whole cube has a unique sink, and the USO
problem is to find the unique sink.

We say that an orientation is \emph{acyclic} if it contains no cycles. If the
orientation $\Psi$ is a USO and it is acyclic, then we say that it is an AUSO.

\paragraph{\bf Specific orientations.}

An orientation $\Psi$ is \emph{combed} in dimension $i$ if every edge in
dimension $i$ has the same orientation. Formally, dimension $i$ is \emph{combed
towards $b \in \{0, 1\}$} if $v_i \oplus \Psi(v)_i = b$ for all $v \in C$. We
say that an orientation $\Psi$ is \emph{fully combed} if every dimension of
$\Psi$ is combed.

We say that an orientation over a $d$-dimensional cube $C$ is \emph{recursively
combed} if there exists a dimension $i$ in which it is combed, and if both the
$v_i = 0$ and $v_i = 1$ facets of $C$ are recursively combed whenever $d > 1$.
Note that the two facets might be combed in different dimensions.

Fully combed and recursively combed orientations are AUSOs. This can be proved
using the product construction of Schurr and Szab\'o~\cite[Lemma~3]{SS04}.
Specifically, if $\Psi$ is an orientation of a cube $C$ that is a USO on both
of the facets $v_i = 0$ and $v_i = 1$, and if $\Psi$ is combed in dimension
$i$, then $\Psi$ is a USO. Moreover, if $\Psi$ is an AUSO on both facets and
combed in dimension $i$, then $\Psi$ is an AUSO.

\section{Face surgery}
\label{sec:facesurgery}

\paragraph{\bf Absorbing faces.}

We say that a face $f$ is \emph{absorbing} in $\Psi$ if every edge that has
exactly one endpoint in $f$ is oriented towards $f$. Formally, this
means that for every $v \in F(f)$, we have $\Psi(v)_i = 0$ whenever $f_i \ne
\blank$. We say that two faces $f$ and $g$ \emph{intersect} if $F(f) \cap F(g)
\ne \emptyset$. 

Schurr and Szab\'o~\cite[Lemma~5, pp.~633--634]{SS04} prove the following two
properties about absorbing faces.

\begin{lemma}[{\cite[Lemma~5]{SS04}}]
\label{lem:absorbing}
Let $\Psi$ be a unique sink orientation of a cube $C$, and let $f$ be an
absorbing face of $\Psi$. 
\begin{enumerate}
\item For every face $g$ that intersects $f$, the sink of $g$ according to
$\Psi$ is the sink of $F(f) \cap F(g)$. Moreover, the global sink of $\Psi$ is
the sink of $f$.

\item If $\Phi$ is a unique sink orientation of $F(f)$, and $\Psi'$ is the orientation
obtained by replacing the orientation of $\Psi$ within $F(f)$ with $\Phi$,
while leaving the orientation of all other edges unchanged, then $\Psi'$ is a
USO. Moreover, if $\Psi$ and $\Phi$ are both acyclic, then $\Psi'$ is also
acyclic.
\end{enumerate}
\end{lemma}

The first point states that an absorbing face of a USO must contain its sink.
The second point says that we can replace the orientation within an absorbing
face with any other USO without breaking the global USO property over the whole
cube.

\paragraph{\bf Safe vertices.}

Let $f$ be a face of $\Psi$. We say that a vertex $v \not\in F(f)$
is \emph{safe} for $f$ if there exists a dimension $i$ such that
$f_i \ne \blank$, $v_i \ne f_i$, and $\Psi(v)_i = 1$. In other words, there
exists an outgoing edge from $v$ that moves it toward the face $f$. 

The following lemma states that absorbing faces place safety constraints on all
other vertices in the cube, and this property will play a critical role in our
lower bound constructions.

\begin{lemma}
\label{lem:safe}
If $f$ is an absorbing face of a USO $\Psi$, then every vertex $v \not\in F(f)$
is safe for $f$. 
\end{lemma}
\begin{proof}
Let $v \not\in F(f)$ be a vertex, and let $g$ be the face such that $g_i =
\blank$ whenever $v_i \ne f_i$ and $f_i \ne \blank$, and $g_i = v_i$ otherwise.
Let $u$ be the point defined so that $u_i = f_i$ whenever $v_i \ne f_i$ and
$f_i \ne \blank$, and $u_i = v_i$ otherwise, and observe that $u$ lies in
$F(f)$ and $F(g)$, so $g$ intersects $f$. 
So Point 1 of Lemma~\ref{lem:absorbing} implies that the sink of $g$ lies
within $f$. Hence the unique sink of $g$ is not $v$, and $v$ must therefore
have at least one outgoing edge within $g$, implying that $v$ is safe for $f$. 
\end{proof}

To see why this is important, suppose that a querier has made a sequence of
queries, and that our lower bound now wants to choose some face of the cube to
be an absorbing face. The consequence of Lemma~\ref{lem:safe} is that we can
only choose faces $f$ such that all queries made so far outside $f$ are safe
for $f$.

\paragraph{\bf Face surgery.}

We can now state the face surgery lemma, which will power both of our lower
bounds. In short, face surgery will be applied to make a specific face $f$ of a
recursively combed orientation absorbing. 

The proof of the following lemma can be found in Appendix~\ref{app:fs}.

\begin{lemma}
\label{lem:fs}
Let $\Psi$ be a recursively combed orientation of $C$, and let $f$ be a face. 
There exists an AUSO $\Psi'$ such that all of the following
hold.
\begin{enumerate}
\item The face $f$ is absorbing in $\Psi'$. 
\item For every vertex $v \not\in F(f)$, if $v$ is safe for $f$ in $\Psi$, then $\Psi'(v)
= \Psi(v)$. 
\item For every vertex $v \in C$ and every dimension $i$ with $f_i = \blank$
we have $\Psi'(v)_i = \Psi(v)_i$. 
\end{enumerate}
\end{lemma}

To see why this is useful, suppose that a querier has made a sequence of
queries, and that we have responded in a way that is consistent with some
recursively combed USO $\Psi$. If we pick some face $f$ such that all queries made so
far are safe for $f$ in $\Psi$, then Lemma~\ref{lem:fs} states that we can
reorient~$\Psi$ into another orientation $\Psi'$ in which $f$ is absorbing, without
the querier noticing that we did so: the second point of the lemma states that none of their queries are affected by the face surgery procedure.

\section{The randomized lower bound}
\label{sec:randomized}

We will use Yao's principle to prove our lower bound, meaning that we will
construct a distribution of AUSOs and show a lower bound for every adaptive
deterministic algorithm against that distribution. Yao's principle will then
transfer that into a lower bound against randomized algorithms.

\paragraph{\bf The base orientation.}

We start by defining a distribution over recursively combed orientations that
we call the \emph{base} orientations. A base orientation for a cube $C$ is
constructed using the following procedure.
\begin{itemize}
\item Choose a random bit $b \in \{0, 1\}$. Comb dimension $1$ in the direction
given by $b$. 

\item If $C$ is one-dimensional then stop. Otherwise, use recursion to randomly
choose two independent orientations for the $v_1 = 0$ and $v_1 = 1$ faces of $C$.
\end{itemize}
The resulting orientation is recursively combed by construction, and so it is
an AUSO.

The purpose of the base orientation $\Psi$ is that, with high probability, it
is difficult for a querier to find a vertex with small out-degree. The first
query $v^1$ that a querier makes will receive a random orientation controlled by the
independently selected bits for each of the dimensions, and so on average we
would expect half of the edges to be outgoing. A natural approach would then 
be to select the next query $v^2$ by flipping the smallest dimension $i$ such
that $\Psi(v^1)_i = 1$: this allows the algorithm to keep the incoming edges in
the dimensions $j < i$, while also making dimension $i$ an incoming edge. But
since we change face in dimension $i$, this gives us entirely fresh random bits
in dimensions $j > i$, and we still expect half of those to be outgoing edges.
So it is not difficult to see that this approach takes, with high probability,
linearly many steps in $d$ to find a vertex with low out-degree.

The following lemma formally proves that no other adaptive deterministic query
algorithm can do significantly better than this approach. The proof can be
found in Appendix~\ref{app:baselinear}.

\begin{lemma}
\label{lem:baselinear}
Let $\Psi$ be a base orientation sampled according to the procedure above. For
every adaptive deterministic query algorithm $\mathcal{A}$ that makes at most $\lfloor d / 32
\rfloor$ queries to $\Psi$, the probability that $\mathcal{A}$ queries a vertex
with fewer than $\lceil d / 8 \rceil$ outgoing edges is at most $0.84^d$.
\end{lemma}

\paragraph{\bf The distribution of AUSOs.}

We construct a probability distribution over AUSOs in the following way. We
start with a $d$-dimensional cube $C$ in which no edge is oriented, and we
build the orientation for $C$ recursively.

\begin{enumerate}
\item Randomly choose a base orientation $\Psi_1$ for $C$ using the procedure
above. 

\item 
Let $k = 184 \cdot (1 + \lfloor \log_2 d \rfloor)$. If the current cube has $m$
dimensions and $m - k < d/2$, then stop and return $\Psi_1$. Otherwise, randomly and uniformly
sample a subset $H$ of size $k$ from the dimensions $1$ through $m$ without
replacement. These will be the \emph{hidden dimensions}. 

\item 
For each dimension $i \in H$, randomly and uniformly select a bit $q_i \in \{0,
1\}$. Construct the \emph{hidden face} $f^H$ so that $f^H_i = q_i$ for each $i
\in H$, and set $f^H_j = \blank$ for each $j \not\in H$.

\item Apply face surgery using Lemma~\ref{lem:fs} for face $f^H$ in $\Psi_1$ to
create $\Psi_2$. 

\item 
Recursively generate a randomly chosen orientation $\Phi$ for the face $f^H$.
Apply Point 2 of Lemma~\ref{lem:absorbing} to replace the orientation within
$f^H$ in $\Psi_2$ with $\Phi$ to create $\Psi$, which is the final
orientation.
\end{enumerate}

The base orientation is an AUSO, and Lemmas~\ref{lem:fs}
and~\ref{lem:absorbing} produce AUSOs when their inputs are AUSOs. So a
straightforward inductive proof can be used to show that $\Psi$ is an AUSO.

\paragraph{\bf The proof.}

We consider one of the AUSOs generated by the distribution given above.
Our goal is to show that any adaptive deterministic algorithm must, with high
probability, spend at least linearly many queries in $d$ before it can determine the
hidden face $f^H$. Once it has found $f^H$, it then faces the same problem
again inductively inside the hidden face.

So let us consider a cube $C$ and an orientation $\Psi$ generated at some
non-terminal stage of the recursion in our random procedure above. Let $m$ be
the number of dimensions in $C$. Recall that Step 2 of the procedure
ensures that $m > d/2$ at such a stage.

We first prove that each vertex that has enough outgoing edges in the base
orientation $\Psi_1$ is safe for $f^H$ with high probability.
The proof of the following lemma can be found in Appendix~\ref{app:basesafe}.

\begin{lemma}
\label{lem:basesafe}
For each vertex $v$ with at least $\lceil m / 8 \rceil$ outgoing edges in
$\Psi_1$, the probability that $v$ is unsafe for $f^H$ is at most $(15/16)^k$.
\end{lemma}

Now we consider a run of an adaptive deterministic algorithm on $\Psi$. We
argue that, with high probability, the first $Q = \lfloor d/64 \rfloor$ queries
made by the algorithm only give it information from the base orientation
$\Psi_1$, which makes it difficult for the algorithm to determine the hidden
face $f^H$. To do this, we use Lemma~\ref{lem:baselinear} to argue that the
algorithm is likely to take linearly many steps before it finds a vertex with
few outgoing edges, and Lemma~\ref{lem:basesafe} to argue that the high
out-degree vertices seen by the algorithm are likely to be safe.
Lemma~\ref{lem:fs} states that the face surgery procedure does not change the
orientation of a safe vertex, so with high probability the algorithm never sees
any of the modifications made by face surgery, meaning that it only receives
information given by the base orientation $\Psi_1$.

We formalize this idea in the following lemma whose proof appears in
Appendix~\ref{app:randomstage}. We fix 
\begin{equation*}
\eps = \left(0.84^{d/2} + Q \cdot (15/16)^k \right).
\end{equation*}

\begin{lemma}
\label{lem:randomstage}
Suppose that an adaptive deterministic query algorithm $\mathcal{A}$ 
is run for $Q = \lfloor d/64 \rfloor$ queries on $\Psi$. With probability at
least $1 - \eps$ we have that
\begin{itemize}
\item $\mathcal{A}$ does not query a vertex in $F(f^H)$, and
\item the responses to all queries made by $\mathcal{A}$ are consistent with
$\Psi_1$.
\end{itemize}
\end{lemma}

We can now move towards showing our lower bound. Lemma~\ref{lem:randomstage}
states that with high probability the first $Q$ queries made by the algorithm
will not fall inside $f^H$. In the case where this actually happens, we can
then reveal the full post-face surgery orientation $\Psi_2$ to the algorithm
along with $f^H$. But the algorithm learns nothing about the orientation
inside $f^H$, since that is determined by the substitution in Step 5. The
algorithm now faces exactly the same problem inductively inside~$f^H$, and 
Lemma~\ref{lem:randomstage} states that it must, with high probability, now
spend at least $Q$ more queries inside $f^H$ before it can make further progress.

To formalize this, let $l$ be the depth of the recursion, and let $\Psi^1 =
\Psi$, $\Psi^2$, \dots, $\Psi^l$ be the sequence of recursively constructed
orientations used when constructing $\Psi$, where $\Psi^{i+1}$ is the
orientation that is substituted into the hidden face in Step 5 to construct
$\Psi^i$. Let $P_i(t)$ be the largest probability that an adaptive
deterministic query algorithm finds the sink of $\Psi^i$ in at most $t$
queries. The following lemma captures the idea that the algorithm needs to
spend $Q$ queries on each orientation $\Psi^i$ with high probability.

The proof of the following lemma can be found in Appendix~\ref{app:randomprob}.

\begin{lemma}
\label{lem:randomprob}
For each $i < l$ we have $P_i(Q + t) \le \eps + P_{i+1}(t)$.
\end{lemma}

The bound given in Lemma~\ref{lem:randomprob} now allows us to prove that any
adaptive deterministic algorithm applied to our construction requires
$\Omega(l \cdot Q)$ queries to find a sink with constant probability.
The proof of the following lemma can be found in Appendix~\ref{app:randomsuccess}.

\begin{lemma}
\label{lem:randomsuccess}
Let the $d$-dimensional orientation $\Psi$ be chosen randomly according to our
construction. For sufficiently large $d$, every adaptive deterministic
algorithm that makes at most $(l - 1) \cdot Q$ queries outputs the sink of
$\Psi$ with probability at most $d^{-15}$. 
\end{lemma}

Recall that $Q = \Theta(d)$, and that $l$ is the depth of the recursion, where
each recursive step consumes $k = \Theta(\log d)$ dimensions, and we stop the
first time more than $d/2$ dimensions would be consumed. So $l = \Theta(d /
\log d)$, and our lower bound is therefore $\Omega(l \cdot Q) = \Omega(d^2 /
\log d)$. We can now apply Yao's principle to obtain our main result, which is
a query lower bound against randomized algorithms. 
The proof of the following theorem can be found in Appendix~\ref{app:randommain}.

\begin{theorem}
\label{thm:randommain}
Every adaptive randomized algorithm that finds the sink of every $d$-dimensional AUSO
with constant probability requires $\Omega(d^2/\log d)$ queries in
expectation on some input.
\end{theorem}

\section{The deterministic lower bound}
\label{sec:deterministic}

\subsection{The Schurr-Szab{\'o} approach}

We start by describing the approach used by Schurr and Szab{\'o} to show a
deterministic $\Omega(d^2/\log d)$ lower bound~\cite{SS04}. They define an
adversary that answers queries made by the algorithm, which we will call the
\emph{SS adversary}. We present a somewhat simplified version of their approach using our more general \emph{face surgery} framework.

\paragraph{\bf Labels.}

The adversary maintains a set of \emph{labels} $L \subset \{1, 2, \dots, d\}$.
We use $C_L$ to denote a cube that has exactly the dimensions given in $L$.  
The adversary also maintains a recursively combed orientation $\Phi$ defined
over $C_L$. 

The adversary maintains an invariant over $L$ and $\Phi$, which we will now
define. Let $v^1, v^2, \dots, v^k$ be the vertices that the algorithm has
queried so far, and let $\Psi$ be the partial orientation containing the
answers $\Psi(v^1)$, $\Psi(v^2)$, \dots, $\Psi(v^k)$ that the adversary has
given to those queries. For every vertex $v$, we use $v_L$ to denote the
restriction of~$v$ to the dimensions in $L$. The adversary ensures the
following properties hold.
\begin{enumerate}
\item There is at most one label for every query, meaning that $|L| \le k$.
\item The labels separate the queries, meaning that for every distinct pair of
queries $v^a$ and $v^b$ we have $v^a_L \ne v^b_L$. 
\item Dimensions not in $L$ are outgoing at all queried vertices, meaning that $\Psi(v^a)_i
= 1$ whenever $i \not\in L$. 
\item $\Phi$ is a 
recursively combed orientation over $C_L$ such that, for every query $v^a$,
we have $\Phi(v^a_L) = \Psi(v^a)_L$. The idea here is that $\Phi$ records the
non-outgoing edges that the adversary has revealed, and ensures that they are
consistent with an AUSO over the cube restricted to the dimensions in $L$. 
\end{enumerate}
Initially the adversary sets $L = \emptyset$.

\paragraph{\bf Extending $\Phi$ to a larger set of labels.}

At each step, the orientation $\Phi$ is a recursively combed orientation over
the cube $C_L$ whose dimensions are given by the current set of labels $L$.
When the adversary adds new dimensions to $L$ creating a larger set $L'$, it
will need to extend $\Phi$ to the new larger cube $C_{L'}$. The following
lemma, which is proved in Appendix~\ref{app:phi}, states that we can do this.
In particular, note that the two preconditions are Points 2 and 4 of the
invariant, and the conclusion states that Point 4 of the invariant is satisfied
for the new larger set of labels.

\begin{lemma}
\label{lem:phi}
Let $L \subseteq L' \subseteq \{1, 2, \dots, d \}$, and let $\Phi$ be a
recursively combed orientation of $C_L$. 
Let $v^1, v^2, \dots, v^k$ be vertices of $C$, and let $\Psi$ be a partial
orientation that gives orientations to each vertex $v^a$. If 
\begin{itemize}
\item for every distinct pair of
vertices $v^a$ and $v^b$ we have $v^a_L \ne v^b_L$, and
\item for every vertex $v^a$, we have $\Phi(v^a_L) = \Psi(v^a)_L$,
\end{itemize}
then there is a recursively combed orientation $\Phi'$ of $C_{L'}$ satisfying
\begin{itemize}
\item for every $v \in C_{L'}$ we have $\Phi'(v)_L = \Phi(v_L)$, and
\item for every vertex $v^a$ we have $\Phi'(v^a_{L'}) = \Psi(v^a)_{L'}$. 
\end{itemize}
\end{lemma}

\paragraph{\bf Responding to a query.}

When the algorithm makes a new query $v^{k+1}$, the adversary responds in the
following way.

\begin{itemize}
\item If $v^{k+1}_L \ne v^a_L$ for every previous query $v^a$, then we respond
by setting
\begin{equation*}
\Psi(v^{k+1})_i = \begin{cases}
\Phi(v^{k+1}_L)_i & \text{if $i \in L$,} \\
1 & \text{otherwise.}
\end{cases}
\end{equation*}
Observe that this response maintains all four requirements of the invariant.

\item If there exists a previous query $v^a$ such that $v^{k+1}_L = v^a_L$,
then note that Point 2 of the invariant implies that $v^a$ must be unique.
If $v^{k+1} = v^a$ then respond with $\Psi(v^a)$. 
Otherwise, select some dimension $j \not\in L$ such that $v^{k+1}_j \ne v^a_j$
and create the new set of labels $L' = \{j\} \cup L$. Then set 
\begin{equation*}
\Psi(v^{k+1})_i = \begin{cases}
0 & \text{if $i = j$,} \\
\Psi(v^a)_i & \text{otherwise.}
\end{cases}
\end{equation*}
This maintains properties 1 through 3 of the invariant, and in particular the
new label $j$ separates $v^{k+1}$ from $v^a$. 

For the fourth property, we need to extend $\Phi$ to a cube containing the
dimensions in $L$ together with the new dimension $j$. This can be done by applying
Lemma~\ref{lem:phi} with $L' = L \cup \{j\}$ to the vertices $v^1$ through
$v^k$ to produce a new orientation $\Phi'$ for $C_{L'}$. That lemma ensures
that $\Phi'(v^b_{L'}) = \Psi(v^b)_{L'}$ for each $b \le k$. For the vertex
$v^{k+1}$ we must also show that 
$\Phi'(v^{k+1}_{L'}) = \Psi(v^{k+1})_{L'}$. For each dimension $i \in L$ this
holds because
\begin{align*}
\Phi'(v^{k+1}_{L'})_i
&=\Phi(v^{k+1}_L)_i\\
&=\Phi(v^a_L)_i\\
&=\Psi(v^a)_i\\
&=\Psi(v^{k+1})_i,
\end{align*}
where the first equality holds due to 
Lemma~\ref{lem:phi}, the second holds because $v^{k+1}_L = v^a_L$ by assumption, the third holds by Point 4
of the invariant, and the fourth holds by our choice of
$\Psi(v^{k+1})$. 
For dimension $j$ this holds because
\begin{align*}
\Phi'(v^{k+1}_{L'})_j
&=1-\Phi'(v^a_{L'})_j\\
&=1-\Psi(v^a)_j\\
&=0\\
&=\Psi(v^{k+1})_j,
\end{align*}
where the first equality holds because $\Phi'$ is an orientation and
$v^{k+1}_{L'}$
and $v^a_{L'}$ share an edge in $C_{L'}$, the second equality holds due to
Lemma~\ref{lem:phi}, the third equality holds because Point 3 of the invariant
ensures that $v^a$ has an outgoing edge in dimension $j$, and the final
equality holds due to our choice of $\Psi(v^{k+1})$. 
\end{itemize}

\paragraph{\bf A recursive lower bound.}

The overall adversary proceeds in stages. In each stage, the adversary uses the
procedure described above to respond to queries. 
At the end of each stage, the adversary selects a hidden face, makes it
absorbing using face surgery, and then moves to a new stage inside the hidden
face.

More specifically, suppose that we are at some stage of this recursion, and
that the current cube has $m$ dimensions. The adversary continues for $m -
\lceil \log_2 m \rceil$ queries. At this point, there are still at least $k =
\lceil \log_2 m \rceil$ dimensions not in $L$. The adversary selects a set of
hidden dimensions $H \subseteq \{1, 2, \dots, m\}$ of size $k$ such that $H
\cap L = \emptyset$. Note that there are $2^k \ge m$ disjoint faces that can be
obtained by fixing dimensions in $H$, and that the algorithm has made $m - k <
m$ queries. Thus there exists a face $f^H$ that the algorithm has not queried
at all.
 
We can extend $\Phi$ to a recursively combed orientation over the
entire cube using Lemma~\ref{lem:phi}. Point 3 of the invariant implies that all queries made during this stage must be
safe for $f^H$.
Thus we can apply the face surgery Lemma~\ref{lem:fs} to
make $f^H$ absorbing in $\Phi$ without changing the orientation that we have
revealed for any queried vertex. We can then reveal the modified $\Phi$ at all
vertices outside $f^H$ to the algorithm, and cleanly recurse into a new stage
inside $f^H$ using Lemma~\ref{lem:absorbing}. 

A stage on a cube with $m$ dimensions forces the algorithm to make $m -
\lceil \log_2 m \rceil$ queries. In particular, the stages where $m \ge d/2$
force the algorithm to make $\Omega(d)$ queries. There are $\Omega(d / \log d)$
stages with $m \ge d/2$, so this proves the $\Omega(d^2 / \log d)$ query lower
bound.

\subsection{A modified SS adversary}

We will run a sequence of SS adversaries, where later adversaries will be
initialized with orientations that have already been determined by previous
adversaries. To support this, we need to modify the original SS approach.

\paragraph{\bf The invariant.}

The modified adversary will be run on a given face $g$ of the cube. As before,
the adversary will keep track of a sequence of vertices $v^1$, $v^2$, $\dots$,
$v^k$ whose orientation has already been determined by a partial orientation
$\Psi$, along with a set of labels
$L$ and a recursively combed orientation $\Phi$ over a cube with the dimensions
from $L$. Since the adversary now runs on the face $g$, we will additionally
ensure that $v^a \in F(g)$ for all vertices $v^a$, and that $L$ contains only
dimensions that are free in $g$.

We slightly modify the invariant that the adversary maintains. The lines marked
with a $\mathbf(\star)$ are modified from the original SS adversary.

\begin{enumerate}
\item $\mathbf(\star)$ We have $|L| \le k - 1$ whenever $k \ge 1$.
\item For every distinct pair $v^a$ and $v^b$ we have $v^a_L \ne v^b_L$. 
\item $\mathbf(\star)$
For every vertex $v^a$, there are at most $Q = \lfloor d/8 \rfloor$ free
dimensions of $g$ in which $v^a$ has an incoming edge.
\item $\Phi$ is a recursively combed orientation such that, for every vertex
$v^a$, we have $\Phi(v^a_L) = \Psi(v^a)_L$. 
\end{enumerate}

Point 1 has been slightly strengthened from $|L| \le k$ to $|L| \le k - 1$.
Point 3 weakens the original requirement: before we insisted that every edge
not in $L$ was outgoing, whereas now we permit edges not in $L$ to be incoming,
but we insist that every vertex has large out-degree. Points 2 and 4 are
unchanged.

\paragraph{\bf Initializing the adversary.}

The modified adversary will sometimes be initialized with 
a non-empty sequence of distinct vertices $v^1$, $v^2$, $\dots$, $v^k$ whose
orientations $\Psi(v^1)$, $\Psi(v^2)$, $\dots$, $\Psi(v^k)$ have already been
determined. We need to initialize the set $L$ and orientation $\Phi$ to satisfy
the invariant with respect to these vertices.

We require two properties of the initial vertices $v^a$. 
\begin{itemize}
\item Every vertex $v^a$ has at most $Q$ incoming edges in dimensions that are
free in $g$.
\item The partial orientation $\Psi$ can be extended to a recursively combed
orientation $\Psi'$ of the face $g$.
\end{itemize}
The first point immediately gives us Point 3 of the invariant. We must build
$L$ and $\Phi$ so that the other three points hold as well.

We do so using an algorithm that proceeds recursively over the recursively
combed orientation $\Psi'$. Let $i$ be the first dimension in the recursive
construction of $\Psi'$. 
\begin{itemize}
\item If there is at most one vertex $v^a$, then set $L = \emptyset$ and
set $\Phi$ to be an empty orientation, and then return
those values. 

\item If all vertices $v^a$ lie in the face $v_i = 0$ or $v_i = 1$, recurse
into that face, and return the $L$ and $\Phi$ values returned by that recursive call
unchanged.

\item Otherwise, allocate each vertex $v^a$ to the face in dimension $i$ that
contains it, and recurse on those two faces giving two sets of labels $L_0$ and
$L_1$, and two orientations $\Phi_0$ and $\Phi_1$ for the $v_i = 0$ and $v_i =
1$ faces, respectively. We return $L = \{i\} \cup L_0 \cup L_1$. We also return
a new orientation $\Phi$ that is constructed in the following way. We first
extend both $\Phi_0$ and $\Phi_1$ to the cube $C_{L_0 \cup L_1}$ using
Lemma~\ref{lem:phi}. Then we construct $\Phi$ on $C_L$ so that it follows the
extended~$\Phi_0$ and $\Phi_1$ orientations on the $v_i = 0$ and $v_i = 1$
faces, and it combs dimension $i$ in the same orientation as $\Psi'$. 
\end{itemize}

We must verify that this algorithm constructs $L$ and $\Phi$ so that they
satisfy the inductive invariant. As we have mentioned, our assumptions
immediately give us Point 3.
\begin{itemize}
\item Point 1 of the invariant holds because we only add a new label
to $L$ when a recursive call splits the set of vertices into two non-empty
pieces, and thus we can view the process that constructed $L$ as a binary tree whose leaves are exactly the
vertices $v^1$ through $v^k$, and such a tree has exactly $k - 1$ internal
nodes. This means that $L$ has at most $k-1$ dimensions (some dimensions may
have split more than once in different branches, meaning that $L$ may have fewer
than $k - 1$ dimensions in total). 

\item
Point 2 holds because for any distinct pair of vertices $v^a$ and $v^b$, we can
recover a dimension $i \in L$ such that $v^a_i \ne v^b_i$ by looking at the
recursive call that allocates those two vertices to different faces. 

\item
Finally, Point 4 requires that $\Phi$ is recursively combed, and that its
orientation is consistent with $\Psi$. Both properties can be shown by
induction. 
For recursive combing, 
Lemma~\ref{lem:phi} ensures that the extensions of $\Phi_0$ and $\Phi_1$ are
recursively combed, and then we place a new fully combed dimension between them. 
So the result of each recursive call is a recursively combed orientation.
To see that $\Phi$ is consistent with $\Psi$ on each vertex $v^a$, observe that
we always comb in the same direction as $\Psi'$ when we add a new dimension to
$L$, and the extensions provided by Lemma~\ref{lem:phi} also maintain consistency
with $\Psi$. 
\end{itemize}

\paragraph{\bf Responding to a query.}

The original SS query responses need only a minor adjustment for the new
invariant. Suppose that we receive a new query $v^{k+1}$, and that $k + 1 \le
Q$. 

\begin{itemize}
\item If $v^{k+1}_L \ne v^a_L$ for every vertex $v^a$, then we respond
by setting
\begin{equation*}
\Psi(v^{k+1})_i = \begin{cases}
\Phi(v^{k+1}_L)_i & \text{if $i \in L$,} \\
1 & \text{otherwise.}
\end{cases}
\end{equation*}
This is unchanged from the original SS response, and 
it still maintains all four requirements of the new invariant.

\item If there exists a vertex $v^a$ such that $v^{k+1}_L = v^a_L$,
then, as before, Point 2 of the invariant implies that $v^a$ must be unique.
If $v^{k+1} = v^a$ then respond with $\Psi(v^a)$. 
Otherwise, select some dimension $j \not\in L$ such that $v^{k+1}_j \ne v^a_j$
and construct the new set of labels $L' = \{j\} \cup L$. Then set 
\begin{equation*}
\Psi(v^{k+1})_i = \begin{cases}
\Psi(v^a)_i & \text{if $i \in L$,} \\
1 - \Psi(v^a)_i & \text{if $i = j$,} \\
1 & \text{otherwise.}
\end{cases}
\end{equation*}
This is a modification to, and a generalization of, the original SS response in
this case. The SS response simply copied the orientation of $v^a$ while
orienting dimension $j$ inward at $v^{k+1}$. Our new invariant permits $v^a$ to
have incoming edges in dimensions that are not in $L$, and so we cannot
guarantee that $v^a$ has an outgoing edge in dimension $j$, or in any other
dimension not in $L$. So this definition directly sets the orientation of
$v^{k+1}$ in dimension $j$ to be the opposite of the orientation of $v^a$, and
directly sets all other dimensions not in $L$ to be outgoing at $v^{k+1}$.
This is a generalization: if the orientation of $v^a$ satisfied the original SS
invariant, then this definition would coincide with the SS orientation.

Point 1 of the invariant holds because we add one new label to $L$ and 
also one new vertex $v^{k+1}$, so the inequality still holds. Point 2 holds for the
same reasons as before. Point 3 holds because $k + 1 \le Q$ and
therefore there are at most $Q$ labels in $L'$. All edges at $v^{k+1}$ are outgoing
except for those in dimensions $L'$, which might have incoming edges. So this
means that $v^{k+1}$ has at most $Q$ incoming edges. 

For Point 4, we again need to extend $\Phi$ to cover the new label set $L' =
\{j\} \cup L$. This is done in the same way as before using
Lemma~\ref{lem:phi}. The argument for correctness is the same except in
dimension $j$, where we now have
\begin{align*}
\Phi'(v^{k+1}_{L'})_j
&=1-\Phi'(v^a_{L'})_j\\
&=1-\Psi(v^a)_j\\
&=\Psi(v^{k+1})_j.
\end{align*}

\end{itemize}

\paragraph{\bf Summary.}

The following lemma summarizes the properties of the modified SS adversary.

\begin{lemma}
\label{lem:modifiedsummary}
Suppose that we are given a face $g$, and a sequence of vertices 
$v^1$, $v^2$, $\dots$, $v^k$ with $k \le Q$, whose
orientations $\Psi(v^1)$, $\Psi(v^2)$, $\dots$, $\Psi(v^k)$ have already been
determined such that
\begin{itemize}
\item every vertex $v^a$ has at most $Q$ incoming edges in dimensions that are
free in $g$, and
\item the partial orientation $\Psi$ can be extended to a recursively combed
orientation $\Psi'$ of the face $g$.
\end{itemize}
Then we can run the modified SS adversary for $Q - k$ further steps while
maintaining the modified SS invariant. After every step, the partial
orientation is consistent with $\Psi$ on $v^1$ through $v^k$ and can be
extended to a recursively combed orientation of $g$. 
\end{lemma}
\begin{proof}
We have shown that the preconditions allow us to initialize $L$ and $\Phi$ so
that the invariant is satisfied. We have also shown how to respond to each new
query $v^{k+1}$ when $k + 1 \le  Q$ while maintaining the invariant. The fact that
the orientation after each step can be extended to a recursively combed
orientation of $g$ follows by applying Lemma~\ref{lem:phi} to the current value
of $\Phi$ with $L'$ containing every free dimension of $g$. 
\end{proof}

\subsection{Splitting an adversary}

Once a modified SS adversary on a face $g$ has a set of $k = Q$ points $v^1$,
$v^2$, $\dots$, $v^k$ with orientations $\Psi(v^1)$, $\Psi(v^2)$, $\dots$,
$\Psi(v^k)$, we then \emph{split} the adversary into two \emph{child}
adversaries. We call the original adversary the \emph{parent} adversary.

The idea is to pick some dimension $i \not\in L$ that is free in $g$, and to
initialize two new child adversaries on the faces $g^0$ and $g^1$ of $g$, in
which $g^0_i = 0$ and $g^1_i = 1$, respectively. We allocate the vertices $v^a$
to the appropriate child: $v^a$ is given to the child on $g^0$ if $v^a_i = 0$
and it is given to the child on $g^1$ otherwise. 

We also commit to an orientation on dimension $i$. We choose a bit $p \in \{0,
1\}$ to denote the \emph{preferred} side of the split, and ideally we would
like to comb dimension $i$ in direction $p$.

\paragraph{\bf Exceptional edges and mirrored orientations.}

The problem with combing dimension $i$ in direction $p$ is that $\Psi$ may have
already revealed an edge that is oriented in direction $1 - p$ in dimension
$i$. We call these \emph{exceptional} edges, and formally an edge is
exceptional if it is incident to a vertex $v^a$ and $v^a_i \oplus \Psi(v^a)_i =
1 - p$. We comb dimension $i$ in direction $p$ except at any edge that is
exceptional, which we leave untouched. 

This then leaves us with the problem of ensuring that the resulting orientation
is a USO. A recursively combed orientation is always an AUSO, but flipping some
edges within a recursively combed orientation may break the USO property. To
handle this, we use the following well-known fact about USOs.

\begin{lemma}[\cite{SS04}]
\label{lem:flippable}
Let $\Psi$ be a USO, let $(v, u)$ be an edge in dimension $i$, and let $\Psi'$ be the result of
flipping the orientation of $(v, u)$ in $\Psi$. If $\Psi(v)_j = \Psi(u)_j$ for
all $j \ne i$, then $\Psi'$ is a USO.
\end{lemma}

In other words, if both ends of an edge have the same out-map except for the
orientation of the edge itself, then we can flip that edge and the resulting
orientation is still a USO. This allows us to handle an exceptional edge: if $v^a$
is oriented in direction $1-p$ in dimension $i$, then we allocate $v^a$ to the
appropriate child, and then we give a \emph{mirrored} copy $u^a$ to the other
child, where $u^a_j = v^a_j$ for all $j \ne i$, and $u^a_i = 1 - v^a_i$, and
$\Psi(u^a)_j = \Psi(v^a)_j$ for all $j \ne i$ and $\Psi(u^a)_i = 1 -
\Psi(v^a)_i$. So
both children see a commitment to a mirrored orientation on either side of the
edge, which they will then respect in their own orientations. When we come to
build the final USO, Lemma~\ref{lem:flippable} will imply that the flipped
exceptional edge will not break the USO property.

\paragraph{\bf Choosing a split.}

We will specifically choose the splitting dimension $i$ and preferred side $p$
to ensure that the preferred child receives at most $\lfloor 2Q/3 \rfloor$ of
the parent's vertices.
The proof of the following lemma can be found in Appendix~\ref{app:split}.

\begin{lemma}
\label{lem:split}
Suppose that $g$ has at least $d/2$ free dimensions, and that the modified
adversary runs on $g$ until it contains $Q$ vertices. There exists a dimension
$i \not\in L$ that is free in $g$ and preferred direction $p$ such that at
least $Q/3$ vertices $v^a$ satisfy $v^a_i \ne p$ and $\Psi(v^a)_i = 1$. 
\end{lemma}

In other words, we can select $i$ and $p$ so that at least $Q/3$ vertices are
assigned to the non-preferred child, and those vertices are oriented in
direction $p$ in dimension $i$, meaning that they will not be given mirrored
copies. Thus, the total number of vertices assigned to the preferred child,
including any other mirrored copies, cannot exceed $\lfloor 2Q/3 \rfloor$. 

The proof of the lemma uses Points 1 and 3 of the modified SS invariant to
argue that each vertex has outgoing edges in at least two-thirds of the free
dimensions outside $L$. A counting argument can then be used to find a specific
dimension $i$ in which at least $2Q/3$ vertices have outgoing edges. We can
then choose $p$ so that at least $Q/3$ of the vertices lie on the non-preferred
side and have outgoing edges toward the preferred side.

\paragraph{\bf Summary.}

We summarize the properties of a split with the following lemma, whose proof
can be found in Appendix~\ref{app:splitsummary}.

\begin{lemma}
\label{lem:splitsummary}
Suppose that $g$ has at least $d/2$ free dimensions, and that the modified
adversary runs on $g$ until it contains $Q$ vertices.
Then we can split into two child adversaries along some dimension~$i \not\in L$ and
preferred direction $p$ such that all of the following hold.
\begin{itemize}
\item Both children satisfy the preconditions of a modified SS adversary.
\item The preferred child inherits at most $\lfloor 2Q/3 \rfloor$ vertices and the
non-preferred child inherits at most $Q$ vertices.
\item Any two USOs produced by the children that are consistent with their
inherited vertices can be combined into a USO for the parent in which every
exceptional edge is oriented in direction $1-p$, and every other edge in
dimension $i$ is oriented in direction $p$. The resulting USO is consistent
with the orientations given for every vertex of the parent adversary.
\end{itemize}
\end{lemma}

\subsection{A tree of adversaries}

We build a tree of modified SS adversaries that will respond to the querier. We
start with a single leaf containing a modified SS adversary that is allocated
to the entire cube. Whenever the algorithm makes a query, we find the leaf of
the tree that is responsible for the face containing that query, and the
adversary for that leaf will respond to the query. Whenever a leaf in the tree
contains $Q$ vertices, we split that adversary into two children, who then
continue independently.

\paragraph{\bf Sealing a leaf.}

Recall from Lemma~\ref{lem:splitsummary} that a non-preferred child might
inherit all of the vertices from its parent. This is potentially problematic,
because the algorithm may be able to quickly generate a long branch of the
tree by repeatedly forcing non-preferred children to split.

To deal with this, we \emph{seal} any leaf that has been generated by a large
number of non-preferred splits. Specifically, whenever we generate a leaf for a
face $g$ whose path to the root passes through $Q$ non-preferred children, we do not
allocate an adversary to that leaf. Instead we commit to a fixed orientation of
$g$ and use that orientation to respond to all further queries within $g$. 

Formally, a sealed leaf on a face $g$ will still receive a sequence of vertices
$v^1$, $v^2$, $\dots$, $v^k$ from its parent, and orientations $\Psi(v^1)$,
$\Psi(v^2)$, $\dots$, $\Psi(v^k)$ that it must respect. These values also
satisfy the initialization conditions of a modified SS adversary, which means
that $\Psi$ can be extended to a recursively combed orientation $\Psi'$ of $g$.
A sealed leaf simply commits to $\Psi'$ and responds to any query $v$ made on
$g$ by returning $\Psi'(v)$. 

The intuition for why sealing a leaf on $g$ makes sense is that, because the leaf has
many non-preferred ancestors, every vertex in $g$ has high out-degree. 
\begin{itemize}
\item Every vertex $v \in F(g)$ that has not been given an orientation by
$\Psi$ has an outgoing edge in every dimension corresponding to an ancestor in
a non-preferred split.

\item A vertex $v \in F(g)$ that has been given an orientation by $\Psi$ may be
part of an exceptional edge, so the argument above might not work. In this case
though, the initialization conditions for the leaf ensure that $v$ has at most
$Q = \lfloor d/8 \rfloor$ incoming edges among the dimensions in $g$, and we
will soon argue that $g$ contains at least $d/2$ free dimensions, meaning that
$v$ also must have high out-degree.
\end{itemize}
This means that every vertex in $g$ is safe for many possible hidden faces, and
so sealing $g$ will not constrain us too much in the future.

\paragraph{\bf The overall adversary.}

We can now formally state the overall adversary that will answer the
algorithm's queries. We maintain a tree of modified adversaries. Initially this
tree contains a single modified adversary that is assigned to the entire cube.
It is initialized with an empty set of vertices and an empty orientation
$\Psi$. 

Whenever the algorithm makes a query at a vertex $v$ we do the following. 
\begin{enumerate}
\item Find the leaf of the tree that is responsible for the face $g$ containing
$v$, and use it to respond to the query at $v$.
Specifically, the adversary gives an orientation for dimensions in $g$, while
the splits in the tree assign orientations to the dimensions outside $g$.

\item If the leaf is a modified adversary that now contains $Q$ vertices, split
it using Lemma~\ref{lem:splitsummary}, creating two new children in the tree. If
the path from the root to the non-preferred child has $Q$ nodes that are
non-preferred children, then seal that leaf using the procedure above.

\item Splitting a modified adversary may, on the non-preferred side, create a
new child that also contains $Q$ vertices. So we repeat Point 2 above until no
leaf in the tree is a modified adversary that contains $Q$ vertices. 
\end{enumerate}

The following lemma summarizes the properties of the adversary, and its proof
can be found in Appendix~\ref{app:tree}.

\begin{lemma}
\label{lem:tree}
Throughout the first $Q^2$ queries the tree satisfies all of the
following properties. 
\begin{enumerate}
\item Every node of the tree has depth strictly less than $4 \cdot Q$.
\item Every face assigned to a node has at least $d/2$ free dimensions.
\item The tree contains at most $1 + 2 \cdot Q^3$ nodes. 
\item There exists a USO of the entire cube that is consistent with the
response given to every query made by the algorithm.
\end{enumerate}
\end{lemma}

The high-level arguments for these points are as follows. Point 1 follows
because we seal any node whose non-preferred depth reaches $Q$, and
Lemma~\ref{lem:splitsummary} states that at least
$\lceil Q/3 \rceil$ further queries are needed to split a preferred child. So
the algorithm needs many queries to produce a branch with high depth. Point 2
holds because each split fixes exactly one dimension and because Point 1 has
already argued that we cannot split too many times. Point 3 holds because each
query can cause at most $Q$ splits. A query can cause more than one split
when non-preferred children repeatedly split, but our sealing procedure
limits such a sequence to $Q$ splits. Point 4 holds because
Lemma~\ref{lem:modifiedsummary} says that each adversary at a leaf can produce an
orientation that is consistent with the vertices that it holds, and
Lemma~\ref{lem:splitsummary} says that we can combine the orientations for the
adversary leaves and the sealed leaves inductively up the tree into an
orientation for the entire cube.

\subsection{The hidden face}

After the algorithm has made $Q^2$ queries, we then proceed to choose a hidden
face $f^H$. Our strategy is the same as for the randomized lower bound: we will
apply face surgery to $f^H$ to make it absorbing, and then cleanly recurse into
another stage inside $f^H$. 

The difference here is that $f^H$ may span many unsealed leaves of the tree.
Moreover, the orientation of the cube is no longer guaranteed to be recursively
combed, so we cannot apply face surgery directly to make $f^H$ absorbing.
Instead, we will apply face surgery independently to each of the relevant
leaves of the tree, and then carefully glue the orientations back together to
ensure that $f^H$ is absorbing in the final orientation. For this we require
two properties of the hidden face which are given by the following lemma, whose
proof can be found in Appendix~\ref{app:dethidden}.

\begin{lemma}
\label{lem:dethidden}
For sufficiently large values of $d$, after the algorithm has made $Q^2$
queries, we can select a hidden face $f^H$ with $O(\log d)$ fixed dimensions
that satisfies both of the following properties.
\begin{itemize}
\item For every unsealed leaf on a face $g$, and every vertex $v^a$ in that
leaf, there exists a dimension $i$ that is fixed in $f^H$ and free in $g$
such that $v^a_i \ne f^H_i$ and $\Psi(v^a)_i = 1$. 
\item For every sealed leaf, there exists an ancestor node in the tree that
split on dimension $i$ and preferred direction $p$ such that the leaf lies on
the non-preferred side of the split, and $f^H_i = p$. 
\end{itemize}
\end{lemma}

The first property states that $v^a$ is safe for $f^H$ using an edge that lies
within the face $g$, which will be needed when we apply face surgery to that
face. The second property states that the hidden
face does not intersect any sealed leaf, and furthermore that the leaf lies on
the non-preferred side of the split.
Note that these two properties imply that no queried vertex lies in $f^H$.

The high-level idea behind the proof is that we have been careful to ensure
that there are many choices that can be used to satisfy the two properties of
the lemma. For the first property, Point 3 of the modified SS adversary
invariant states that vertices $v^a$ within the face $g$ have high out-degree
within $g$. So there are many ways we could choose $f^H$ while making $v^a$
safe within $g$. Meanwhile, a sealed leaf is on the non-preferred side of $Q$
splits, and so there are many splits we can choose to satisfy the second point.
This enables us to use a probabilistic argument to argue that a face $f^H$
satisfying all the requirements simultaneously must exist.

\paragraph{\bf Making $f^H$ absorbing.}

Once we have selected $f^H$, we then need to make it absorbing. We define the
\emph{restriction} of $f^H$ to a face $g$ to be the face $f^H_g$ where
\begin{equation*}
\left(f^H_g \right)_i = \begin{cases}
g_i & \text{if $g_i \ne \blank$,} \\
f^H_i & \text{otherwise.}
\end{cases}
\end{equation*}
That is, we further restrict the face $g$ by fixing 
every dimension that is free in $g$ and fixed in $f^H$ to its value in $f^H$.

The following recursive procedure determines whether a node is \emph{relevant}. 
\begin{itemize}
\item The root of the tree is relevant. 
\item If a relevant node has been split along dimension $i$ with preferred side
$p$ then the following hold.
\begin{itemize}
\item If $f^H_i = p$ then the preferred child is relevant and the other child
is not relevant.
\item Otherwise, both children are relevant. 
\end{itemize}
\end{itemize}
A node that is not relevant is \emph{irrelevant}. In particular, every
sealed leaf is irrelevant. By our choice of $f^H$, the procedure marks
either the leaf itself or one of its ancestors as irrelevant.

To make $f^H$ absorbing, we will need to modify the orientations of the
relevant nodes. We will apply face surgery to make $f^H_g$ absorbing in each
relevant leaf, and then at each relevant internal node on a face $g$ we will
inductively glue the two orientations of the children together to make $f^H_g$
absorbing within $g$. This is done formally in the following lemma, whose proof
can be found in Appendix~\ref{app:glue}.

\begin{lemma}
\label{lem:glue}
Let $g$ be a relevant node of the tree. There is a USO $\Psi'$ of $g$
satisfying all of the following.
\begin{itemize}
\item The face $f^H_g$ is absorbing in $\Psi'$. 
\item The orientation $\Psi'$ is consistent with all queries made within $g$
and also all orientations inherited by the adversary for $g$. 
\item All queries made within $g$ and all vertices received by the adversary for
$g$ lie outside $f^H_g$. 
\end{itemize}
\end{lemma}

Observe that for the root node, this lemma states that $\Psi'$ is a USO of the
whole cube, that $f^H$ is absorbing within $\Psi'$ and has received no queries,
and that $\Psi'$ is consistent with all queries made by the algorithm. This
enables us to begin a fresh stage within $f^H$.

\subsection{The overall result}

The analysis now follows the same setup used by the SS lower bound and our
randomized lower bound.

Each stage proceeds on a cube with $m$ dimensions, and can continue for $Q^2$
queries where $Q = \lfloor m/8 \rfloor$. After
$Q^2$ queries have been made we can select a hidden face $f^H$ that fixes
$O(\log d)$ dimensions. We can then make $f^H$ absorbing without changing the
answers to any queries made by the algorithm, and then cleanly recurse into
$f^H$ using Lemma~\ref{lem:absorbing}. 

In particular, the algorithm cannot terminate early while correctly identifying
the sink. If the algorithm does not complete the stage and instead terminates
while guessing the location of a sink, then the adversary can
supply the missing queries itself, and select the hidden face $f^H$ as usual.
Since the adversary can reveal any USO on $f^H$ before it is queried, if $f^H$
contains at least two vertices, the 
adversary can always place the sink at some vertex in $f^H$ that the algorithm
did not guess.

Each stage consumes $O(\log d)$ dimensions, and so there are $\Omega(d / \log
d)$ stages in which $m \ge d / 2$. Each of those stages forces the algorithm to
make $Q^2 = \Omega(m^2) = \Omega(d^2)$ queries. So the algorithm must make at
least $\Omega(d^3/\log d)$ queries in total to find a sink. This gives us our
main theorem.

\begin{theorem}
Every adaptive deterministic algorithm that finds the sink of every $d$-dimensional
USO requires $\Omega(d^3/\log d)$ queries in the worst case. 
\end{theorem}

\bibliographystyle{alphaurl}
\bibliography{references}

\appendix

\section{Proofs for Section~\ref{sec:facesurgery}}

\subsection{Proof of Lemma~\ref{lem:fs}}
\label{app:fs}

\begin{proof}
We proceed by induction on $d$, with the case $d = 0$ being immediate.
Since $\Psi$ is recursively combed, there is a dimension $i$ combed
towards some bit $b$ such that both facets
\[
C_0 = \{v \in C : v_i = 0\}
\qquad\text{and}\qquad
C_1 = \{v \in C : v_i = 1\}
\]
are recursively combed or singletons. We distinguish two cases according
to whether any edge in dimension $i$ leaves $F(f)$.

\smallskip
\noindent\emph{Case 1.} Suppose that $f_i = \blank$ or $f_i = b$.
For each $a \in \{0,1\}$ such that $C_a$ intersects $f$, we apply the
induction hypothesis to the face $F(f) \cap C_a$ within $C_a$. We leave
all other edges unchanged, including all edges in dimension $i$. Both
facets are now AUSOs and dimension $i$ remains combed towards $b$, so
the product construction implies that the resulting orientation $\Psi'$
is an AUSO. We verify the three properties in turn.
\begin{enumerate}
\item By induction, $F(f) \cap C_a$ is absorbing within each facet $C_a$
that intersects $f$. If $f_i = b$, then every edge in dimension $i$
incident to $F(f)$ already points into $F(f)$. Hence $f$ is absorbing.

\item Let $v \in C_a$ be safe for $f$ in $\Psi$. If $C_a$ is disjoint
from $f$, then we have left every edge incident to $v$ unchanged.
Otherwise, either $f_i = \blank$ or $v_i = f_i$, so dimension $i$ cannot
witness the safety of $v$. Thus $v$ is safe for $F(f) \cap C_a$ within
$C_a$. The induction hypothesis preserves its out-map within $C_a$, and
we left its edge in dimension $i$ unchanged. Hence $\Psi'(v) = \Psi(v)$.

\item Every dimension $j \ne i$ that is free in $f$ remains free in
$F(f) \cap C_a$ whenever $C_a$ intersects $f$. The induction hypothesis
therefore preserves all edges in these dimensions, and we left all edges
in dimension $i$ unchanged.
\end{enumerate}

\noindent\emph{Case 2.} Suppose that $f_i = 1-b$. Let $g$ be the face
obtained from $f$ by freeing dimension $i$. We will make $g$ absorbing
and then reverse the edges in dimension $i$ within $F(g)$. Since
dimension $i$ is combed towards $b$, we have
\[
v_i \ne f_i \quad\Longrightarrow\quad v_i = b
\quad\Longrightarrow\quad \Psi(v)_i = 0.
\]
Thus every dimension witnessing safety for $f$ also witnesses safety for
$g$. In particular, every vertex safe for $f$ in $\Psi$ lies outside $F(g)$.

Since $g_i = \blank$, Case 1 gives an AUSO $\widehat{\Psi}$ in which $g$
is absorbing. By Point 3 of Case 1, dimension $i$ remains combed towards
$b$. We obtain $\Psi'$ by reversing every edge in dimension $i$ within
$F(g)$. The two facets of $F(g)$ perpendicular to $i$ are unchanged, and
dimension $i$ is now combed towards $f_i$ within $F(g)$. By the product
construction, the new orientation of $F(g)$ is an AUSO. Since $g$ is
absorbing in $\widehat{\Psi}$, Point 2 of Lemma~\ref{lem:absorbing}
implies that $\Psi'$ is an AUSO of the entire cube.
\begin{enumerate}
\item Every edge between $F(f)$ and the complement of $F(g)$ points into
$F(f)$, since $g$ is absorbing. Every edge between $F(f)$ and
$F(g) \setminus F(f)$ is in dimension $i$ and now points into $F(f)$.
Hence $f$ is absorbing.

\item Every vertex safe for $f$ in $\Psi$ is safe for $g$ and hence lies
outside $F(g)$. Case 1 preserves its out-map, and none of the subsequent
reversals are incident to it.

\item Every dimension free in $f$ is also free in $g$, so Case 1 preserves
all edges in these dimensions. The subsequent reversals affect only
dimension $i$, which is fixed in $f$. \qedhere
\end{enumerate}
\end{proof}

\section{Proofs for Section~\ref{sec:randomized}}

\subsection{Proof of Lemma~\ref{lem:baselinear}}
\label{app:baselinear}

\begin{proof}
For each vertex $v \in C$ and each $k \in \{0,1,\dots,d\}$, we define the
\emph{score} of the length-$k$ prefix of $v$ to be
\[
s(v,k) = k - 3\sum_{i=1}^k \Psi(v)_i.
\]
We start with a score of zero and examine the dimensions in increasing
order, adding one for each incoming edge and subtracting two for each
outgoing edge. In particular, if $v$ has fewer than $\lceil d/8 \rceil$
outgoing edges, then $s(v,d) > d - 3d/8 = 5d/8$.

Let $q = \lfloor d/32 \rfloor$. We may assume that $\mathcal{A}$ makes
exactly $q$ queries at distinct vertices $v^1,\dots,v^q$, since we can
answer repeated queries using previous responses and use any remaining
queries to examine new vertices. Let $M_0 = 0$ and, for each
$t \in \{1,\dots,q\}$, let
\[
M_t = \max_{\substack{1 \le a \le t\\0 \le k \le d}} s(v^a,k)
\]
be the highest score attained by any prefix of the first $t$ queries.
It suffices to bound the probability that $M_q > 5d/8$.

\smallskip
\noindent\emph{Progress in a single query.}
Let $\mathcal{H}_{t-1}$ denote the history of the first $t-1$ queries and
their responses. Since $\mathcal{A}$ is deterministic, fixing
$\mathcal{H}_{t-1}$ also fixes $v^t$. Let $\ell$ be the length of the
longest prefix that $v^t$ shares with any previously queried vertex,
where $\ell = 0$ if $t = 1$. Since the queries are distinct, $\ell < d$.

By construction of the base orientation, the direction in which dimension
$i$ is combed at a vertex $v$ is determined by the random bit associated
with the prefix $(v_1,\dots,v_{i-1})$. The bits associated with distinct
prefixes are independent. We consider the contributions to the score of
$v^t$ from the shared prefix, the next dimension, and the remaining
dimensions.
\begin{enumerate}
\item For every $k \le \ell$, we have $s(v^t,k) \le M_{t-1}$. Indeed, if
$t > 1$, some previously queried vertex agrees with $v^t$ in its first
$\ell$ dimensions and hence has the same edge orientations in those
dimensions. For $t = 1$, the inequality follows from $s(v^1,0) = M_0 = 0$.

\item In dimension $\ell+1$ the score can increase by at most one.
Thus $s(v^t,\ell+1) \le M_{t-1} + 1$.

\item For each $i > \ell+1$, the bit determining the orientation of
dimension $i$ at $v^t$ has not been revealed by any previous query.
Otherwise, some previously queried vertex would agree with $v^t$ in its
first $i-1 > \ell$ dimensions, contradicting the choice of $\ell$.
Since the history depends only on the bits revealed by previous queries,
$\Psi(v^t)_{\ell+2},\dots,\Psi(v^t)_d$ remain independent and uniformly
distributed conditional on $\mathcal{H}_{t-1}$.
\end{enumerate}

\noindent\emph{The maximum of the random walk.}
After dimension $\ell+1$, the score thus evolves as a random walk whose
steps are $1$ and $-2$ with equal probability. Let $X_1,X_2,\dots$ be
independent random variables with this distribution, and let
\[
Z_n = \max_{0 \le k \le n}\sum_{i=1}^k X_i.
\]
We show by induction on $n$ that for all integers $n,j \ge 0$,
\[
\Pr[Z_n \ge j] \le \left(\frac58\right)^j.
\]
The claim is immediate if $n = 0$ or $j = 0$. Otherwise, conditioning on
the first step and applying the induction hypothesis gives
\begin{align*}
\Pr[Z_n \ge j]
&= \frac12 \Pr[Z_{n-1} \ge j-1]
  + \frac12 \Pr[Z_{n-1} \ge j+2]\\
&\le \frac12 \left(\frac58\right)^{j-1}
  + \frac12 \left(\frac58\right)^{j+2}\\
&= \left(\frac58\right)^j \left(\frac45 + \frac{25}{128}\right)
 \le \left(\frac58\right)^j.
\end{align*}
To bound the exponential moment of $Z_n$, we write $(3/2)^{Z_n}$ as a
telescoping sum and take expectations. Applying the tail bound yields
\begin{align*}
\mathbb{E}\left[\left(\frac32\right)^{Z_n}\right]
&= 1 + \sum_{j=1}^{\infty}
\left(\left(\frac32\right)^j -
\left(\frac32\right)^{j-1}\right)\Pr[Z_n \ge j]\\
&\le 1 + \frac12 \sum_{j=1}^{\infty}
\left(\frac32\right)^{j-1}\left(\frac58\right)^j\\
&= 1 + \frac5{16}\sum_{j=0}^{\infty}
\left(\frac{15}{16}\right)^j = 6.
\end{align*}

\noindent\emph{Progress over all queries.}
For the $t$-th query, take $X_j = 1 - 3\Psi(v^t)_{\ell+1+j}$ for
$1 \le j \le d-\ell-1$. Conditional on $\mathcal{H}_{t-1}$, these steps
have the distribution above. Since the score is at most $M_{t-1}+1$
up to and including dimension $\ell+1$, we have
\[
M_t - M_{t-1} \le 1 + Z_{d-\ell-1}.
\]
The exponential moment bound holds for every walk length, so for every
history $\mathcal{H}_{t-1}$ we obtain
\[
\mathbb{E}\left[
\left(\frac32\right)^{M_t-M_{t-1}}
\;\middle|\;\mathcal{H}_{t-1}
\right]
\le \frac32 \cdot
\mathbb{E}\left[
\left(\frac32\right)^{Z_{d-\ell-1}}
\;\middle|\;\mathcal{H}_{t-1}
\right]
\le \frac32 \cdot 6 = 9.
\]
Since $M_{t-1}$ is determined by $\mathcal{H}_{t-1}$, it follows that
\begin{align*}
\mathbb{E}\left[\left(\frac32\right)^{M_t}\right]
&= \mathbb{E}\left[
\left(\frac32\right)^{M_{t-1}}
\mathbb{E}\left[
\left(\frac32\right)^{M_t-M_{t-1}}
\;\middle|\;\mathcal{H}_{t-1}
\right]\right]\\
&\le 9 \cdot \mathbb{E}\left[\left(\frac32\right)^{M_{t-1}}\right].
\end{align*}
Iterating this inequality from $M_0 = 0$ gives
$\mathbb{E}[(3/2)^{M_q}] \le 9^q$. By Markov's inequality and the choice
of $q$, the probability that $\mathcal{A}$ queries a vertex with fewer
than $\lceil d/8 \rceil$ outgoing edges is at most
\begin{align*}
\Pr\left[M_q > \frac{5d}{8}\right]
&\le \frac{\mathbb{E}[(3/2)^{M_q}]}{(3/2)^{5d/8}}
 \le 9^q \left(\frac23\right)^{5d/8}\\
&\le \left(9^{1/32} \left(\frac23\right)^{5/8}\right)^d
 \le 0.84^d. \qedhere
\end{align*}
\end{proof}

\subsection{Proof of Lemma~\ref{lem:basesafe}}
\label{app:basesafe}

\begin{proof}
Fix the base orientation $\Psi_1$ and a vertex $v$ with at least
$\lceil m/8 \rceil$ outgoing edges in $\Psi_1$. Let
\[
S = \{i \in \{1,2,\dots,m\} : \Psi_1(v)_i = 1\}
\qquad\text{and}\qquad
D = \{i \in H : v_i \ne q_i\}.
\]
Thus $S$ is the set of dimensions in which $v$ has an outgoing edge, and
$D$ is the set of hidden dimensions in which $v$ disagrees with $f^H$.
We have $|S| \ge m/8$, and $v$ is safe for $f^H$ if and only if
$S \cap D \ne \emptyset$.

Each of the $k$ draws has probability $|S|/(2m) \ge 1/16$ of yielding a
dimension in $S \cap D$. Since we sample the dimensions in $H$ uniformly
without replacement, these events need not be independent. We therefore
condition on $|D|$. Given $H$, the bits $q_i$ for $i \in H$ are independent
and uniform, so each dimension in $H$
belongs to $D$ independently with probability $1/2$. Hence for each
$r \in \{0,1,\dots,k\}$,
\[
\Pr[|D| = r] = \binom{k}{r}\left(\frac12\right)^k.
\]
Conditional on $|D| = r$, the set $D$ is a uniformly random $r$-element
subset of the $m$ dimensions, since $H$ is uniform and all $r$-element
subsets of $H$ are equally likely. It follows that
\begin{align*}
\Pr[v \text{ is unsafe for } f^H \mid |D| = r]
&= \Pr[S \cap D = \emptyset \mid |D| = r]\\
&= \frac{\binom{m-|S|}{r}}{\binom{m}{r}}\\
&\le \left(\frac{m-|S|}{m}\right)^r
 \le \left(\frac78\right)^r.
\end{align*}
The first inequality holds because each time we sample a dimension outside
$S$ without replacement, the proportion of remaining dimensions outside
$S$ can only decrease. Summing over $r$ and applying the binomial theorem
gives
\begin{align*}
\Pr[v \text{ is unsafe for } f^H]
&= \sum_{r=0}^k \Pr[|D| = r] \cdot
\Pr[v \text{ is unsafe for } f^H \mid |D| = r]\\
&\le \sum_{r=0}^k \binom{k}{r}\left(\frac12\right)^k
\left(\frac78\right)^r\\
&= \left(\frac12\right)^k \left(1 + \frac78\right)^k
 = \left(\frac{15}{16}\right)^k. \qedhere
\end{align*}
\end{proof}

\subsection{Proof of Lemma~\ref{lem:randomstage}}
\label{app:randomstage}

\begin{proof}
Let $v^1,\dots,v^Q$ be the first $Q$ vertices queried by $\mathcal{A}$
when run on the base orientation $\Psi_1$. We first bound the probability
that any of these vertices is unsafe for $f^H$ in $\Psi_1$. We then show
that if all of them are safe, the first $Q$ queries and responses are
identical in the runs of $\mathcal{A}$ on $\Psi_1$ and on $\Psi$.

\smallskip
\noindent\emph{Out-degrees in the base orientation.}
Let $E_1$ be the event that each of $v^1,\dots,v^Q$ has at least
$\lceil m/8 \rceil$ outgoing edges in $\Psi_1$. Since we are at a
non-terminal stage of the recursion, $m > d/2$ and hence
\[
Q = \lfloor d/64 \rfloor \le \lfloor m/32 \rfloor.
\]
Applying Lemma~\ref{lem:baselinear} to the run of $\mathcal{A}$ on the
$m$-dimensional base orientation gives
\[
\Pr[\overline{E_1}] \le 0.84^m \le 0.84^{d/2}.
\]

\noindent\emph{Safety for the hidden face.}
Let $E_2$ be the event that each of $v^1,\dots,v^Q$ is safe for $f^H$
in $\Psi_1$. Fix any choice of $\Psi_1$ for which $E_1$ holds. Since
$\mathcal{A}$ is deterministic, this fixes the entire sequence
$v^1,\dots,v^Q$. The distribution of $f^H$ remains unchanged because we
choose $f^H$ independently of $\Psi_1$. Each $v^a$ has at least
$\lceil m/8 \rceil$ outgoing edges in $\Psi_1$, so Lemma~\ref{lem:basesafe}
and a union bound give
\begin{align*}
\Pr[\overline{E_2} \mid \Psi_1]
&\le \sum_{a=1}^Q
\Pr[v^a \text{ is unsafe for } f^H \mid \Psi_1]\\
&\le Q \cdot \left(\frac{15}{16}\right)^k.
\end{align*}
This bound holds for every choice of $\Psi_1$ for which $E_1$ holds.
Averaging over these choices and using the bound on $\Pr[\overline{E_1}]$
gives
\begin{align*}
\Pr[\overline{E_2}]
&\le \Pr[\overline{E_1}] + \Pr[\overline{E_2} \mid E_1]\\
&\le 0.84^{d/2} + Q \cdot \left(\frac{15}{16}\right)^k = \eps.
\end{align*}

\noindent\emph{Agreement of the two runs.}
Suppose that $E_2$ holds. For each $a \in \{1,\dots,Q\}$, Point 2 of
Lemma~\ref{lem:fs} implies that face surgery preserves the out-map of
$v^a$, so $\Psi_2(v^a) = \Psi_1(v^a)$. Since $v^a$ is safe for $f^H$,
it lies outside $F(f^H)$. Replacing the orientation within $F(f^H)$
therefore changes no edge incident to $v^a$. Thus, for every choice of the
recursive orientation $\Phi$, we have
\[
\Psi(v^a) = \Psi_2(v^a) = \Psi_1(v^a)
\qquad\text{for all } a \in \{1,\dots,Q\}.
\]

We now proceed by induction on the number of queries. The first query is
$v^1$ in both runs, and the equality above gives the same response in
each. If the first $a-1$ queries and responses agree, then determinism
implies that $\mathcal{A}$ makes the same $a$-th query $v^a$ in both
runs, and again the responses agree. Thus on $E_2$ the first $Q$ queries
on $\Psi$ all lie outside $F(f^H)$ and their responses agree with
$\Psi_1$. Since $\Pr[E_2] \ge 1-\eps$, the result follows.
\end{proof}

\subsection{Proof of Lemma~\ref{lem:randomprob}}
\label{app:randomprob}

\begin{proof}
Fix $i < l$, and let $\mathcal{A}$ be an adaptive deterministic query
algorithm that finds the sink of $\Psi^i$ with probability $P_i(Q+t)$
using at most $Q+t$ queries. We may assume that $\mathcal{A}$ makes
exactly $Q+t$ queries, since we can extend any shorter run with additional
queries whose responses are ignored. We will use $\mathcal{A}$ to
construct an algorithm $\mathcal{B}$ that makes at most $t$ queries to
$\Psi^{i+1}$.

\smallskip
\noindent\emph{Simulating queries to $\Psi^i$.}
At stage $i$, fix the base orientation $\Psi_1$, the hidden face $f^H$,
and the orientation $\Psi_2$ obtained by applying face surgery. This fixes
every edge of $\Psi^i$ except those lying entirely within $F(f^H)$.
We identify $F(f^H)$ with the cube on its free dimensions. Since we
generate $\Psi^{i+1}$ independently in Step 5, it still has the
distribution used in the definition of $P_{i+1}(t)$.

The algorithm $\mathcal{B}$ simulates a run of $\mathcal{A}$ on $\Psi^i$.
To answer a query at a vertex $v$, it distinguishes two cases.
\begin{enumerate}
\item If $v \notin F(f^H)$, then $\mathcal{B}$ responds with $\Psi_2(v)$
without querying $\Psi^{i+1}$. This response is correct since replacing
the orientation within $F(f^H)$ changes no edge incident to $v$.

\item If $v \in F(f^H)$, then a single query to $\Psi^{i+1}$ at $v$
determines the orientation of every edge incident to $v$ in a dimension
free in $f^H$. Every edge incident to $v$ in a dimension fixed in $f^H$
is incoming, since $f^H$ is absorbing. Thus $\mathcal{B}$ can reconstruct
the entire out-map $\Psi^i(v)$ from this query.
\end{enumerate}

\noindent\emph{Bounding the number of queries.}
If $\mathcal{A}$ queries a vertex in $F(f^H)$ during its first $Q$
queries, $\mathcal{B}$ stops before answering that query and outputs a
fixed vertex of $F(f^H)$. Otherwise, $\mathcal{B}$ simulates the first
$Q$ queries without querying $\Psi^{i+1}$ and needs at most one query to
$\Psi^{i+1}$ for each of the remaining $t$ queries. When the simulation
completes, $\mathcal{B}$ returns the vertex output by $\mathcal{A}$ if it
lies in $F(f^H)$, and the same fixed vertex otherwise.

\smallskip
\noindent\emph{Bounding the success probability.}
Let $S_{\mathcal{A}}$ and $S_{\mathcal{B}}$ be the events that
$\mathcal{A}$ and $\mathcal{B}$ find the sinks of $\Psi^i$ and
$\Psi^{i+1}$, respectively. For every fixed choice of $\Psi_1$, $f^H$
and $\Psi_2$, the algorithm $\mathcal{B}$ is deterministic and makes at
most $t$ queries to $\Psi^{i+1}$. By the definition of $P_{i+1}(t)$,
\[
\Pr[S_{\mathcal{B}} \mid \Psi_1, f^H, \Psi_2] \le P_{i+1}(t).
\]
Averaging over these choices gives $\Pr[S_{\mathcal{B}}] \le P_{i+1}(t)$.

Let $E$ be the event that the first $Q$ queries of $\mathcal{A}$ on
$\Psi^i$ all lie outside $F(f^H)$. By Lemma~\ref{lem:randomstage},
$\Pr[\overline{E}] \le \eps$. On $E$, the simulation is exact and runs
to completion. Since $f^H$ is absorbing in $\Psi^i$, Point 1 of
Lemma~\ref{lem:absorbing} implies that the global sink of $\Psi^i$ is
the sink of $\Psi^{i+1}$. Thus $S_{\mathcal{A}} \cap E \subseteq
S_{\mathcal{B}}$, which gives
\begin{align*}
P_i(Q+t) = \Pr[S_{\mathcal{A}}]
&\le \Pr[\overline{E}] + \Pr[S_{\mathcal{A}} \cap E]\\
&\le \Pr[\overline{E}] + \Pr[S_{\mathcal{B}}]\\
&\le \eps + P_{i+1}(t). \qedhere
\end{align*}
\end{proof}

\subsection{Proof of Lemma~\ref{lem:randomsuccess}}
\label{app:randomsuccess}

\begin{proof}
Since $\Psi = \Psi^1$, it suffices to show that
$P_1((l-1)Q) \le d^{-15}$ for sufficiently large $d$. Applying
Lemma~\ref{lem:randomprob} successively at each of the $l-1$ non-terminal
stages gives
\begin{align*}
P_1((l-1)Q)
&\le \eps + P_2((l-2)Q)\\
&\le 2\eps + P_3((l-3)Q)\\
&\hspace{0.5em}\vdots\\
&\le (l-1)\eps + P_l(0).
\end{align*}
We bound the two terms on the right-hand side separately.

\smallskip
\noindent\emph{The probability of guessing the sink.}
Let $m$ be the dimension of the cube on which $\Psi^l$ is defined. Each
recursive step removes exactly $k$ dimensions, and we only recurse when
the resulting cube has at least $d/2$ dimensions. Hence
\[
m = d-(l-1)k \ge d/2.
\]
At the terminal stage the construction returns a randomly sampled base
orientation. For any fixed vertex $v$, the orientation of the edge in
dimension $i$ at $v$ is determined by the random bit associated with the
prefix $(v_1,\dots,v_{i-1})$. These $m$ prefixes are distinct, so the
orientations of the $m$ edges incident to $v$ are independent and uniformly
random. It follows that
\[
\Pr[v \text{ is the sink of } \Psi^l]
= \Pr[\Psi^l(v)_i = 0 \text{ for every } i \in \{1,\dots,m\}]
= 2^{-m}.
\]
Thus the sink of $\Psi^l$ is uniformly distributed over the vertices of
the cube. A deterministic algorithm that makes no queries must output a
fixed vertex, so $P_l(0) = 2^{-m} \le 2^{-d/2}$.

\smallskip
\noindent\emph{The accumulated error.}
Recall that $\eps = 0.84^{d/2} + Q \cdot (15/16)^k$. We have
$k = 184(1+\lfloor\log_2 d\rfloor) \ge 184\log_2 d$ and
$(15/16)^{184} \le 2^{-17}$, so
\[
\left(\frac{15}{16}\right)^k
\le \left(\frac{15}{16}\right)^{184\log_2 d}
\le \left(2^{-17}\right)^{\log_2 d}
= d^{-17}.
\]
Using $Q = \lfloor d/64 \rfloor$ gives
\[
\eps \le 0.84^{d/2} + \frac{d}{64} \cdot d^{-17}
= 0.84^{d/2} + \frac{1}{64}d^{-16}.
\]
Each step removes at least one dimension, so $l-1 \le d$. Combining the
bounds gives
\begin{align*}
P_1((l-1)Q)
&\le (l-1)\eps + P_l(0)\\
&\le d \cdot 0.84^{d/2} + \frac{1}{64}d^{-15} + 2^{-d/2}\\
&\le d^{-15},
\end{align*}
where the last inequality holds for sufficiently large $d$ since both
$d \cdot 0.84^{d/2}$ and $2^{-d/2}$ are $o(d^{-15})$.
\end{proof}

\subsection{Proof of Theorem~\ref{thm:randommain}}
\label{app:randommain}

\begin{proof}
Let $\mathcal{A}$ be an adaptive randomized algorithm that finds the sink
of every $d$-dimensional AUSO with probability at least $c$, for some
constant $c > 0$. Let $\Psi$ be an AUSO sampled according to our
distribution, and let $T = (l-1)Q$.

Fix a sequence $r$ of random bits for $\mathcal{A}$, giving an adaptive
deterministic algorithm $\mathcal{A}_r$. If $\mathcal{A}_r$ attempts to
make a $(T+1)$st query, we stop it and return an arbitrary vertex.
Whenever $\mathcal{A}_r$ outputs the sink within $T$ queries, this
truncated algorithm also outputs the sink. Since the truncated algorithm
makes at most $T$ queries, Lemma~\ref{lem:randomsuccess} gives
\[
\Pr_{\Psi}[\mathcal{A}_r \text{ outputs the sink of } \Psi
           \text{ within } T \text{ queries}] \le d^{-15}
\]
for sufficiently large $d$. This bound holds for every choice of $r$,
so averaging over the random bits of $\mathcal{A}$ gives
\[
\Pr_{\Psi,r}[\mathcal{A}_r \text{ outputs the sink of } \Psi
             \text{ within } T \text{ queries}] \le d^{-15}.
\]
Consequently, there exists a fixed AUSO $\Psi^*$ in the support of our
distribution such that
\[
\Pr_r[\mathcal{A}_r \text{ outputs the sink of } \Psi^*
      \text{ within } T \text{ queries}] \le d^{-15}.
\]

Let $X$ be the number of queries made by $\mathcal{A}$ on $\Psi^*$.
By assumption, $\mathcal{A}$ finds the sink of $\Psi^*$ with probability
at least $c$. Hence
\begin{align*}
c &\le \Pr[\mathcal{A} \text{ outputs the sink of } \Psi^*]\\
  &\le \Pr[\mathcal{A} \text{ outputs the sink of } \Psi^*
            \text{ within } T \text{ queries}] + \Pr[X > T]\\
  &\le d^{-15} + \Pr[X > T].
\end{align*}
For sufficiently large $d$, we therefore have
$\Pr[X > T] \ge c - d^{-15} \ge c/2$, so
\[
\mathbb{E}[X] \ge T \cdot \Pr[X > T] \ge \frac{c}{2}(l-1)Q.
\]

Recall that $Q = \lfloor d/64 \rfloor = \Theta(d)$ and that each
non-terminal stage of the recursion consumes $k = \Theta(\log d)$
dimensions. Since the recursion stops when consuming a further $k$
dimensions would leave fewer than $d/2$ dimensions, we have
\[
l-1 = \left\lfloor \frac{d}{2k} \right\rfloor
    = \Theta\left(\frac{d}{\log d}\right).
\]
It follows that $\mathbb{E}[X] = \Omega(d^2/\log d)$, as required.
\end{proof}

\section{Proofs for Section~\ref{sec:deterministic}}

\subsection{Proof of Lemma~\ref{lem:phi}}
\label{app:phi}

\begin{proof}
Let $D = L' \setminus L$ be the set of new dimensions. If $D = \emptyset$,
we can take $\Phi' = \Phi$. Otherwise, for each $x \in C_L$, let
\[
F_x = \{v \in C_{L'} : v_L = x\}.
\]
These faces partition $C_{L'}$, and each has $D$ as its set of free
dimensions. Since the labels in $L$ separate the queried vertices, each
$F_x$ contains at most one of $v^1_{L'},\dots,v^k_{L'}$.

\smallskip
\noindent\emph{Orienting the dimensions in $L$.}
For each fixing of the dimensions in $D$, we place a copy of $\Phi$ on
the resulting face. Thus, for every $v \in C_{L'}$ and every $i \in L$,
we set
\[
\Phi'(v)_i = \Phi(v_L)_i.
\]
This ensures that $\Phi'(v)_L = \Phi(v_L)$ for every $v \in C_{L'}$,
as required by the first conclusion of the lemma.

\smallskip
\noindent\emph{Orienting the dimensions in $D$.}
Every edge in a dimension belonging to $D$ lies entirely within exactly
one face $F_x$. We can therefore choose a fully combed orientation of
each $F_x$ independently.
\begin{enumerate}
\item If $F_x$ contains none of the vertices $v^1_{L'},\dots,v^k_{L'}$,
we comb each dimension in $D$ towards an arbitrary bit.

\item If $F_x$ contains $v^a_{L'}$, then for each $i \in D$ we comb
dimension $i$ within $F_x$ towards the bit
\[
b_i(x) = v^a_i \oplus \Psi(v^a)_i.
\]
Thus we comb towards $v^a_i$ if the prescribed edge is incoming at $v^a$,
and towards $1-v^a_i$ if it is outgoing. In either case,
\[
\Phi'(v^a_{L'})_i
= v^a_i \oplus b_i(x)
= v^a_i \oplus v^a_i \oplus \Psi(v^a)_i
= \Psi(v^a)_i.
\]
\end{enumerate}

\noindent\emph{Recursive combing.}
We follow the recursive combing of $\Phi$ until all dimensions in $L$
have been fixed. Suppose that at some stage of this recursion we reach
a face $g$ of $C_L$ in which dimension $i$ is combed towards $b$. Let
$g'$ be the face of $C_{L'}$ obtained by making the same fixings in $L$
and leaving every dimension in $D$ free. For every $v \in F(g')$ we have
$v_L \in F(g)$, so
\[
v_i \oplus \Phi'(v)_i = v_i \oplus \Phi(v_L)_i = b.
\]
Hence we can split $g'$ along the same combed dimension as $g$. Once
all dimensions in $L$ have been fixed, the remaining face is some $F_x$.
Since each $F_x$ is fully combed, we can complete the recursive combing
by taking the dimensions in $D$ in any order.

\smallskip
\noindent\emph{Consistency with the queried vertices.}
For each $v^a$, our construction on the dimensions in $L$ and the second
hypothesis of the lemma give
\[
\Phi'(v^a_{L'})_L = \Phi(v^a_L) = \Psi(v^a)_L.
\]
The orientation chosen within $F_{v^a_L}$ gives
$\Phi'(v^a_{L'})_D = \Psi(v^a)_D$. Since $L' = L \cup D$, it follows
that $\Phi'(v^a_{L'}) = \Psi(v^a)_{L'}$ for every $a$.
\end{proof}

\subsection{Proof of Lemma~\ref{lem:split}}
\label{app:split}

\begin{proof}
Let $D$ be the set of dimensions that are free in $g$ and do not belong
to $L$. If $Q = 0$, then $L = \emptyset$ at initialization and any free
dimension and either preferred direction suffice. Suppose that $Q \ge 1$.
By Point 1 of the modified SS invariant, $|L| \le Q-1$. Since $g$ has at
least $d/2$ free dimensions and $Q = \lfloor d/8 \rfloor$, we have
\[
|D| \ge \frac{d}{2} - |L| \ge 4Q - (Q-1) \ge 3Q.
\]

For each $i \in D$, let
\[
S_i = \{a \in \{1,\dots,Q\} : \Psi(v^a)_i = 1\}.
\]
By Point 3 of the invariant, each vertex $v^a$ has at most $Q$ incoming
edges in dimensions free in $g$. Hence it has outgoing edges in at least
$|D|-Q \ge 2|D|/3$ dimensions in $D$. Counting the pairs $(a,i)$ with
$i \in D$ and $\Psi(v^a)_i = 1$ first by dimension and then by vertex
gives
\[
\sum_{i \in D} |S_i|
= \sum_{a=1}^Q \bigl|\{i \in D : \Psi(v^a)_i = 1\}\bigr|
\ge Q(|D|-Q)
\ge \frac{2Q|D|}{3}.
\]
It follows that some dimension $i \in D$ satisfies $|S_i| \ge 2Q/3$.

Partition $S_i$ according to the value of $v^a_i$. For some bit
$b \in \{0,1\}$, at least $|S_i|/2 \ge Q/3$ indices $a \in S_i$ satisfy
$v^a_i = b$. Choosing $p = 1-b$ gives $v^a_i \ne p$ and
$\Psi(v^a)_i = 1$ for each such $a$.
\end{proof}

\subsection{Proof of Lemma~\ref{lem:splitsummary}}
\label{app:splitsummary}

\begin{proof}
Let $D$ be the set of free dimensions of $g$, and let $L$ and $\Phi$ be
the parent's label set and recursively combed orientation. By
Lemma~\ref{lem:split}, we can choose $i \in D \setminus L$ and a preferred
direction $p$ such that at least $Q/3$ of the parent's vertices satisfy
\[
v^a_i \ne p \qquad\text{and}\qquad \Psi(v^a)_i = 1.
\]
We split $g$ along dimension $i$ into the faces $g^0$ and $g^1$, with
$g^p$ the preferred child. Each vertex $v^a$ is allocated to the child
containing it. If its edge in dimension $i$ is exceptional, that is, if
$v^a_i \oplus \Psi(v^a)_i = 1-p$, we also allocate a mirrored copy $u^a$
to the other child.

\smallskip
\noindent\emph{Initializing the children.}
Let $D' = D \setminus \{i\}$ be the set of free dimensions common to both
children. Each parent vertex contributes at most one vertex to each child,
so neither child inherits more than $Q$ vertices. Since $i \notin L$,
each mirrored copy agrees with its original on $L$. Thus the labels that
separate the parent's vertices also separate the vertices inherited by
each child. By Point 3 of the modified SS invariant, each original vertex
has at most $Q$ incoming edges within its child. The same holds for
each mirrored copy, since $\Psi(u^a)_{D'} = \Psi(v^a)_{D'}$.

Since $L \subseteq D'$, Points 2 and 4 of the invariant allow us to apply
Lemma~\ref{lem:phi} to $\Phi$ and the parent's vertices with $L' = D'$.
This gives a recursively combed orientation $\widehat{\Phi}$ of $C_{D'}$
satisfying $\widehat{\Phi}(v^a_{D'}) = \Psi(v^a)_{D'}$ for every $a$.
For each mirrored copy $u^a$ we also have
\[
\widehat{\Phi}(u^a_{D'})
= \widehat{\Phi}(v^a_{D'})
= \Psi(v^a)_{D'}
= \Psi(u^a)_{D'}.
\]
Thus a copy of $\widehat{\Phi}$ on each child extends all the orientations
inherited by that child. Both children therefore satisfy the preconditions
of Lemma~\ref{lem:modifiedsummary}.

\smallskip
\noindent\emph{The number of inherited vertices.}
Each of the vertices $v^a$ with $v^a_i \ne p$ and $\Psi(v^a)_i = 1$ is
allocated to the non-preferred child. Its edge in dimension $i$ is oriented
towards $p$, since $(1-p) \oplus 1 = p$, so the preferred child receives
no mirrored copy. There are at least $\lceil Q/3 \rceil$ such vertices.
Hence the preferred child inherits at most
$Q - \lceil Q/3 \rceil = \lfloor 2Q/3 \rfloor$ vertices, while the
non-preferred child inherits at most $Q$.

\smallskip
\noindent\emph{Combining the two USOs.}
Let $\Psi^0$ and $\Psi^1$ be any USOs of $g^0$ and $g^1$, respectively,
that agree with their inherited orientations. Placing these USOs on the
two facets of $g$ and combing dimension $i$ towards $p$ gives a USO
$\widehat{\Psi}$ of $g$ by the product construction. For every exceptional
edge $(v^a,u^a)$, the two children respect the prescriptions at its
endpoints, so for every $j \in D'$ we have
\[
\widehat{\Psi}(v^a)_j = \Psi(v^a)_j
= \Psi(u^a)_j = \widehat{\Psi}(u^a)_j.
\]
By Lemma~\ref{lem:flippable}, we can flip this edge while preserving the
USO property. All exceptional edges lie in dimension $i$ and are therefore
pairwise vertex-disjoint. Flipping one leaves the out-maps at the endpoints
of the others unchanged, so we can flip them all in turn.

The resulting USO orients every exceptional edge towards $1-p$ and every
other edge in dimension $i$ towards $p$. This agrees with the parent's
responses in dimension $i$, and the two child USOs preserve those responses
in every dimension in $D'$.
\end{proof}

\subsection{Proof of Lemma~\ref{lem:tree}}
\label{app:tree}

\begin{proof}
Recall that $Q = \lfloor d/8 \rfloor$, and assume that $Q \ge 1$.
We measure the depth of a node by the number of edges on the path from
the root to that node. Since the root is assigned the entire cube and
each split fixes exactly one additional dimension, a node at depth $h$
is assigned a face with $d-h$ free dimensions.

\smallskip
\noindent\emph{Point 1. The depth of the tree.}
Suppose that during the first $Q^2$ queries the adversary creates a node
of depth $4Q$. Consider the first split that creates such a node, and let
$g_0,g_1,\dots,g_{4Q}$ be the nodes on the path from the root to that node.
Every node split up to and including this split had depth at most $4Q-1$,
so its face had at least
\[
d-(4Q-1) > d-4Q \ge d/2
\]
free dimensions. Thus the dimension requirement of
Lemma~\ref{lem:splitsummary} was satisfied at every one of these splits.

We seal a leaf as soon as the path to it contains $Q$ non-preferred
children, and a sealed leaf is never split. Hence at most $Q$ of the
nodes $g_1,\dots,g_{4Q}$ are non-preferred children. At least $3Q$ are
therefore preferred children. Only $g_{4Q}$ can still be a leaf, so at
least $3Q-1$ preferred children on this path have been split.

By Point 2 of Lemma~\ref{lem:splitsummary}, a preferred child inherits at
most $\lfloor 2Q/3 \rfloor$ vertices. To reach $Q$ vertices and split,
each such child must receive at least
\[
Q-\lfloor 2Q/3 \rfloor = \lceil Q/3 \rceil
\]
additional queries. The root starts with no vertices, so it must receive
at least $Q$ queries before it can split.
These sets of queries are disjoint, since each query is answered by a
single leaf and a child only begins receiving queries after its parent
has been split. Thus the number of queries required to create $g_{4Q}$
is at least
\[
Q+(3Q-1)\left\lceil\frac{Q}{3}\right\rceil
\ge Q+(3Q-1)\frac{Q}{3}
= Q^2+\frac{2Q}{3} > Q^2,
\]
a contradiction. Hence every node has depth strictly less than $4Q$.

\smallskip
\noindent\emph{Point 2. The number of free dimensions.}
Let $h$ be the depth of any node in the tree. By Point 1, $h < 4Q$, so
the face assigned to the node has $d-h > d-4Q \ge d/2$ free dimensions.

\smallskip
\noindent\emph{Point 3. The number of nodes.}
Before each query, every unsealed leaf holds fewer than $Q$ vertices.
Only the leaf that answers the query can therefore trigger the first
split. By Point 2 of Lemma~\ref{lem:splitsummary}, the preferred child
inherits at most $\lfloor 2Q/3 \rfloor < Q$ vertices. Hence only the
non-preferred child can split again without receiving another query.

It follows that the splits caused by a single query form a chain in
which each split after the first occurs at the non-preferred child of
the preceding split. Each split adds one non-preferred child to the
continuing path, and we seal that child as soon as the path contains $Q$
non-preferred children. Thus a single query causes at most $Q$ splits,
and the first $Q^2$ queries cause at most $Q^3$ splits. The tree starts
with one node and each split adds two nodes, giving at most $1+2Q^3$
nodes in total.

\smallskip
\noindent\emph{Point 4. Consistency with a USO.}
Fix the tree at any time during the first $Q^2$ queries. We prove by
induction on the height of a node that its face $g$ admits a USO
consistent with all orientations inherited by the node and all responses
given within its subtree, restricted to the dimensions free in $g$.
The inherited orientations include those of mirrored vertices, even if
the algorithm has never queried them.

For an unsealed leaf, Lemma~\ref{lem:modifiedsummary} gives a recursively
combed orientation of $g$ consistent with both the inherited orientations
and the responses given by the leaf. For a sealed leaf, the recursively
combed orientation chosen when it was sealed respects all inherited
orientations and determines every subsequent response within $g$. In
either case this orientation is a USO of $g$.

Now suppose that the node was split along dimension $i$ with preferred
direction $p$. By induction, the children admit USOs $\Psi^0$ and $\Psi^1$
of $g^0$ and $g^1$, respectively, that respect their inherited orientations
and all responses given within their subtrees. By Point 3 of
Lemma~\ref{lem:splitsummary}, we can combine these two USOs into a USO
$\Psi'$ of $g$ consistent with every vertex held by the parent at the
time of the split. This includes all vertices inherited by the parent and
all queries it answered before the split.

Consider a query answered after the split at a vertex $v \in F(g^b)$,
where $b \in \{0,1\}$. In every dimension free in $g^b$, the response
agrees with $\Psi^b$ by induction, and the construction of $\Psi'$ leaves
the orientation within $g^b$ unchanged. In dimension $i$, both the
response and $\Psi'$ orient the edge towards $1-p$ if it is exceptional
and towards $p$ otherwise. These account for all dimensions free in $g$,
which completes the induction. Applying the claim at the root gives a
USO of the entire cube consistent with every response given to the
algorithm.
\end{proof}

\subsection{Proof of Lemma~\ref{lem:dethidden}}
\label{app:dethidden}

\begin{proof}
Fix the tree of adversaries after the algorithm has made $Q^2$ queries.
Let $k = \lceil 128 \ln d \rceil$, and take $d$ sufficiently large that
$k \le d$ and $Q = \lfloor d/8 \rfloor \ge d/16$. We choose a uniformly
random set $H$ of $k$ dimensions from $\{1,\dots,d\}$ without replacement.
For each $i \in H$, we independently choose a uniformly random bit $q_i$.
The hidden face $f^H$ fixes each dimension $i \in H$ to $q_i$ and leaves
all other dimensions free.

\smallskip
\noindent\emph{The probability of satisfying a single requirement.}
Let $S$ be a set of at least $Q$ dimensions, and let $b_i$ be a prescribed
bit for each $i \in S$. We require that $f^H_i = b_i$ for at least one
$i \in S$. As in the proof of Lemma~\ref{lem:basesafe}, we account for
sampling without replacement by conditioning on the number of chosen
dimensions whose bits match the prescribed bits.

Extend the choice of $b_i$ arbitrarily to the dimensions outside $S$,
and let $R = \{i \in H : q_i = b_i\}$. Each dimension in $H$ belongs to
$R$ independently with probability $1/2$, so
\[
\Pr[|R| = r] = \binom{k}{r}\left(\frac12\right)^k
\qquad\text{for } r \in \{0,\dots,k\}.
\]
Conditional on $|R| = r$, the set $R$ is a uniformly random $r$-element
subset of the $d$ dimensions. The requirement fails precisely when
$S \cap R = \emptyset$, and
\[
\Pr[S \cap R = \emptyset \mid |R| = r]
= \frac{\binom{d-|S|}{r}}{\binom{d}{r}}
\le \left(1-\frac{|S|}{d}\right)^r.
\]
The inequality holds because each draw outside $S$ can only decrease the
proportion of remaining dimensions outside $S$. Summing over $r$ and
applying the binomial theorem gives
\begin{align*}
\Pr[S \cap R = \emptyset]
&\le \sum_{r=0}^k \binom{k}{r}\left(\frac12\right)^k
     \left(1-\frac{|S|}{d}\right)^r\\
&= \left(1-\frac{|S|}{2d}\right)^k
 \le \left(1-\frac{Q}{2d}\right)^k\\
&\le \left(\frac{31}{32}\right)^k
 \le e^{-k/32} \le d^{-4}.
\end{align*}

\noindent\emph{Unsealed leaves.}
Fix an unsealed leaf on a face $g$ and a vertex $v^a$ held by its
adversary. Let
\[
S_{g,a} = \{i : g_i = \blank \text{ and } \Psi(v^a)_i = 1\}.
\]
By Point 2 of Lemma~\ref{lem:tree}, at least $d/2$ dimensions are free
in $g$. By Point 3 of the modified SS invariant, at most $Q$ of these
dimensions have incoming edges at $v^a$. Hence
\[
|S_{g,a}| \ge d/2-Q \ge 3Q.
\]
For each $i \in S_{g,a}$, prescribe the bit $b_i = 1-v^a_i$. If $f^H$
fixes any such dimension to its prescribed bit, then $v^a$ has an outgoing
edge within $g$ that moves it towards $f^H$. Thus the first property fails
for $v^a$ with probability at most $d^{-4}$.

\smallskip
\noindent\emph{Sealed leaves.}
Fix a sealed leaf on a face $g$, and let $S_g$ be the set of dimensions
of the ancestral splits for which $g$ lies on the non-preferred side.
The path to $g$ contains exactly $Q$ non-preferred children. Each split
fixes a previously free dimension, so these $Q$ splits use distinct
dimensions and $|S_g| = Q$. For each $i \in S_g$, prescribe the preferred
direction $p_i$ of the corresponding split as the bit $b_i$. If
$f^H_i = p_i$ for any $i \in S_g$, then that split witnesses the second
property for $g$. Hence the second property fails for $g$ with probability
at most $d^{-4}$.

\smallskip
\noindent\emph{Satisfying all requirements simultaneously.}
By Point 3 of Lemma~\ref{lem:tree}, the tree has at most $1+2Q^3$ nodes
and hence at most that many leaves. Each unsealed leaf contributes at
most $Q$ requirements, one for each vertex it holds, including mirrored
vertices. Each sealed leaf contributes one requirement. By a union bound,
the probability that any requirement fails is at most
\[
Q(1+2Q^3)d^{-4} \le 3Q^4d^{-4}
\le 3\left(\frac{d}{8}\right)^4 d^{-4}
= \frac{3}{4096} < 1.
\]
Thus there exists a hidden face $f^H$ satisfying both properties with
exactly $k = \lceil 128 \ln d \rceil = O(\log d)$ fixed dimensions.
\end{proof}

\subsection{Proof of Lemma~\ref{lem:glue}}
\label{app:glue}

\begin{proof}
We proceed by induction on the height of a relevant node in the tree.
Suppose first that $g$ is a relevant leaf. Since every sealed leaf is
irrelevant, $g$ contains a modified SS adversary. By
Lemma~\ref{lem:modifiedsummary}, there exists a recursively combed
orientation $\Psi$ of $g$ consistent with every vertex held by the
adversary.

By the first property of Lemma~\ref{lem:dethidden}, for every such
vertex $v^a$ there exists a dimension $i$ that is free in $g$ and fixed
in $f^H$ such that
\[
v^a_i \ne f^H_i
\qquad\text{and}\qquad
\Psi(v^a)_i = 1.
\]
Since $(f^H_g)_i = f^H_i$, every vertex held by the adversary lies
outside $f^H_g$ and is safe for $f^H_g$ within $g$. Applying
Lemma~\ref{lem:fs} to $\Psi$ gives a USO $\Psi'$ of $g$ in which
$f^H_g$ is absorbing and the out-map of every vertex held by the
adversary is unchanged. These vertices include all vertices inherited
by the adversary and all queries made within $g$, so all three
properties hold.

Now suppose that $g$ is a relevant internal node that was split along
dimension $i$ with preferred direction $p$. Let $g^0$ and $g^1$ be its
two children, and write
\[
h^0 = f^H_{g^0}
\qquad\text{and}\qquad
h^1 = f^H_{g^1}.
\]
For each relevant child $g^b$, the inductive hypothesis gives a USO
$\Psi^b$ satisfying all three properties of the lemma. For any irrelevant
child $g^b$, the construction in the proof of Point 4 of
Lemma~\ref{lem:tree} gives a USO $\Psi^b$ consistent with all orientations
inherited by the child and all queries made within its subtree.

By Point 3 of Lemma~\ref{lem:splitsummary}, we can combine $\Psi^0$ and
$\Psi^1$ into a USO $\widehat{\Psi}$ of $g$ that respects the orientations
of all vertices held by the parent at the time of the split. This includes
all vertices inherited by the parent and all queries it answered before
the split. For queries made after the split, the two child USOs preserve
the responses in every dimension free in the corresponding child. In
dimension $i$, both $\widehat{\Psi}$ and the responses orient every
exceptional edge towards $1-p$ and every other edge towards $p$.

Every vertex held by the parent at the time of the split was passed to
the child containing it, and every subsequent query within $g$ was
answered in the subtree of the child containing it. Hence, for each
relevant child $g^b$, the third property of the inductive hypothesis
implies that $h^b$ contains no vertex inherited by the parent and no
vertex queried within $g$. We distinguish three cases according to the
value of $f^H_i$.

\smallskip
\noindent\emph{Case 1.} Suppose that $f^H_i = \blank$. Both children
are relevant, and
\[
F(f^H_g) = F(h^0) \cup F(h^1).
\]
Every edge in dimension $i$ with one endpoint in $f^H_g$ has its other
endpoint in $f^H_g$, since dimension $i$ is free in $f^H_g$. Hence every
edge with exactly one endpoint in $f^H_g$ lies within one of the two
children. By induction, $h^0$ and $h^1$ are absorbing within their
respective children, so every such edge is oriented towards $f^H_g$.
Since neither $h^0$ nor $h^1$ contains a vertex queried within $g$ or
inherited by the parent, all three properties hold with
$\Psi' = \widehat{\Psi}$.

\smallskip
\noindent\emph{Case 2.} Suppose that $f^H_i = p$. Only the preferred
child is relevant, and $f^H_g = h^p$. By induction, $h^p$ is absorbing
within $g^p$, so it suffices to show that every edge in dimension $i$
incident to $h^p$ is oriented towards $p$.

At the time of the split, the parent passed both endpoints of every
exceptional edge to the respective children, one as an original vertex
and the other as a mirrored copy. In particular, the endpoint in $g^p$
was inherited by the preferred child. By the third property of the
inductive hypothesis for $g^p$, no such endpoint lies in $h^p$. Thus no
exceptional edge is incident to $h^p$, and every edge in dimension $i$
incident to $h^p$ is oriented towards $p$. Hence $f^H_g$ is absorbing
in $\widehat{\Psi}$, and all three properties hold with
$\Psi' = \widehat{\Psi}$.

\smallskip
\noindent\emph{Case 3.} Suppose that $f^H_i = 1-p$. Both children are
relevant, and $f^H_g = h^{1-p}$. Let $h$ be the face obtained from
$f^H_g$ by freeing dimension $i$, so that
\[
F(h) = F(h^0) \cup F(h^1).
\]
By the same argument as in Case 1, $h$ is absorbing in $\widehat{\Psi}$
and contains no vertex queried within $g$ or inherited by the parent.

We construct an orientation $\Phi$ of $h$ by retaining the orientations
of $\widehat{\Psi}$ within $h^0$ and $h^1$ and combing dimension $i$
towards $1-p$ within $h$. The restrictions of $\widehat{\Psi}$ to $h^0$
and $h^1$ are both USOs, so the product construction implies that $\Phi$
is a USO of $h$. Since $h$ is absorbing in $\widehat{\Psi}$, Point 2 of
Lemma~\ref{lem:absorbing} allows us to replace the orientation within $h$
with $\Phi$, giving a USO $\Psi'$ of $g$.

Every edge between $F(f^H_g)$ and a vertex outside $F(h)$ is oriented
towards $F(f^H_g)$, since $h$ was absorbing and none of these edges has
been modified. Every edge between $F(f^H_g)$ and
$F(h) \setminus F(f^H_g)$ lies in dimension $i$ and is oriented towards
$1-p$ by construction. Thus $f^H_g$ is absorbing in $\Psi'$.

Every edge whose orientation we changed has both endpoints in $F(h)$.
Since $h$ contains no vertex queried within $g$ or inherited by the
parent, all previously prescribed orientations are preserved. Finally,
$F(f^H_g) \subseteq F(h)$, so the third property also holds. This
completes the induction.
\end{proof}

\end{document}